\documentclass[journal]{IEEEtran}

\ifCLASSINFOpdf

\else

\fi

\usepackage{amsmath,amssymb,amsthm,amsfonts}
\usepackage{algorithm,algpseudocode}
\usepackage{graphicx}
\usepackage{cite}
\usepackage{bm}
\usepackage{booktabs}
\usepackage{array}
\usepackage{placeins}
\usepackage{todonotes}

\newtheorem{theorem}{Theorem}
\newtheorem{proposition}{Proposition}
\newtheorem{lemma}{Lemma}
\newtheorem{corollary}{Corollary}
\theoremstyle{definition}
\newtheorem{definition}{Definition}
\newtheorem{assumption}{Assumption}
\newtheorem{remark}{Remark}

\begin{document}

\title{Semantic-Aware Scheduling in Heterogeneous Sensor Networks with Overlapping Coverage}

\author{Bowen~Sun,~\IEEEmembership{Member,~IEEE,}~and~Nikolaos~Pappas,~\IEEEmembership{Senior~Member,~IEEE}\thanks{Part of this work was presented at MobiHoc, Tokyo, Japan, in 2026~\cite{sun2026resource}.}
\thanks{B. Sun and N. Pappas are with the Department of Computer and Information Science, Linköping University, Linköping, 58183, Sweden (e-mail: bowen.sun@ieee.org, nikolaos.pappas@liu.se).}\thanks{This work was supported in part by VINNOVA under Grant 2026-00977, by ELLIIT, and by the 6G-LEADER project under Grant 101192080.}
}

\maketitle
\thispagestyle{plain}

\begin{abstract}
We study semantic-aware status-update scheduling for heterogeneous sensors with overlapping coverage. A scheduler selects at most one source--sensor pair per slot to minimize the average cost of actuation error (CAE) under global and per-sensor budgets. Since sensors differ in reliability and delay, source and sensor must be chosen jointly. We formulate a constrained Markov decision process (CMDP) whose Lagrange multipliers determine the transmission prices, so that an update is sent only when the CAE reduction it yields exceeds its price. For small systems, we develop dual search algorithms that compute the optimal policy. Since the state space grows exponentially with the number of sources, for large systems we derive a per-source decomposition that provides a lower bound on the optimal CAE and indices that quantify the long-term value of each update. Because the optimal prices cannot be computed at scale, we let virtual queues set the prices online, and the resulting drift-plus-penalty (DPP) policies enforce all budgets. Lookahead DPP values an update one slot ahead without offline computation, while index-priced DPP uses the indices. We show in closed form that looking one slot ahead suffices in two cases: when all sources change rapidly, and when all sources change at the same rate and all sensors have the same delivery delay. When sources that change at different rates compete for a limited budget, lookahead DPP undervalues the slowly changing ones, and index-priced DPP is needed. Simulations against the exact optimum and the lower bound support these conclusions.
\end{abstract}

\begin{IEEEkeywords}
Semantic communication, remote estimation, sensor scheduling, constrained Markov decision processes.\end{IEEEkeywords}

\section{Introduction}

In networked sensing systems, status updates support decisions based on remotely observed processes. Their value therefore depends on how they affect the decisions at the destination, which motivates goal-oriented communication~\cite{Kountouris2021SemEmpComm}. When transmission opportunities are limited, the scheduler must prioritize updates by the actuation errors they can prevent. 

The consequences of an outdated estimate depend on both the true state and the estimate at the destination. Treating an alarm state as normal can delay a necessary intervention, whereas treating a normal state as an alarm can trigger an unnecessary response, and the two errors can have different costs~\cite{Luo2026DataSignif}. Age of information (AoI)~\cite{Kaul2012AoI} measures update freshness and underlies scheduling in broadcast networks~\cite{Kadota2018AoIScheduling} and Whittle index policies for linear and general age penalties~\cite{Maatouk2021WhittleAoI,Tang2021WhittleCostAoI}, but the age alone does not identify which error is occurring. Age of incorrect information (AoII) accounts for the duration of an incorrect estimate~\cite{Maatouk2020AoII} and admits index policies for Markov sources~\cite{Kriouile2021AoIIMarkov}, but with an unweighted mismatch it treats all incorrect estimates alike. The CAE assigns a cost to each true-state/estimate pair according to its effect at the actuator~\cite{Salimnejad2024RemoteAct,Elessawy2026MPR}, which makes it a task-dependent objective for allocating scarce communication resources.

The scheduling problem becomes more challenging when sensing coverage overlaps. Consider a facility in which several sensors report the operating states of monitored zones, each modeled as a source. A sensor may cover multiple zones, while a zone may be observed by several sensors~\cite{Kalor2023MultiSensor}. For the same urgent update, one covering sensor may offer immediate delivery with a lower success probability, while another offers more reliable delivery after a delay~\cite{Pan2021HeteroChannels}. The preferred choice depends on how quickly the source changes and which actuation error the update can correct. Coverage also creates a resource tradeoff: repeatedly using a sensor for a shared zone consumes transmission budget that may be needed by a zone with no alternative sensor. \emph{Thus, selecting the most urgent source and then assigning a fixed preferred sensor can overlook the value of timely delivery and the future use of that sensor's budget.}

The work closest to ours is~\cite{LuoPappas2024SemAware}, which optimizes CAE for multiple Markov sources sharing one lossy transmitter, so an action selects a source through a fixed communication path. Sensor scheduling and remote estimation for multiple processes~\cite{Han2017SensorScheduling,Sun2025AoIMultiprocess} and constrained age-based scheduling over multiple channels~\cite{Zhou2025AgeMultiChannel} have also been studied. Sensor selection for a joint Markov source with delayed partial observations and AoII objectives~\cite{Cosandal2025SensorSelect} uses dedicated sensors that each reveal part of the joint state. In our setting, each source can be updated through several sensors, and each sensor can serve several sources. The scheduler must therefore jointly choose the source and the covering sensor, accounting for source dynamics, link reliability, and delivery delay, and transmission budgets couple these choices across sources and over time.

We address this joint source--sensor scheduling problem for independent finite-state Markov sources observed by $K$ sensors sharing a time-division multiple-access (TDMA) uplink. A central scheduler observes the source states and the estimates at the destination, selects at most one source--sensor pair per slot, and minimizes the long-run average CAE under global and per-sensor transmission budgets. CMDPs handle average constraints via occupation measures and randomized policies~\cite{Altman1999CMDP,HordijkKallenberg1984,Ross1989MultiConstraint} and have been applied to status updates~\cite{Zakeri2024AoICMDP}. Our problem is a finite average-cost CMDP whose joint state space grows exponentially with the number of sources, which motivates source-level priorities, as in restless-bandit, weakly coupled, and priority-policy models~\cite{Whittle1988RestlessBandits,Hawkins2003Thesis,Adelman2008Weakly,Verloop2016Asymptotic,Hodge2015MultiAction}, and online policies that enforce budgets with virtual queues~\cite{Neely2010Stochastic,WeiYuNeely2018} and learn unknown statistics with upper confidence bounds (UCBs)~\cite{Auer2002UCB}. Our contributions are as follows.
\begin{itemize}
	\item We model the problem as a finite CMDP, show that its Lagrangian cost depends on the multipliers only via the transmission prices of the sensors, characterize optimal policy mixtures, and develop two dual searches that compute the exact optimum.
	\item We decompose a relaxed problem by source to obtain a lower bound on the optimal CAE, exact activation gains for general CAE and overlapping coverage, and restricted-edge indices.
	\item We develop two DPP policies in which virtual queues set the transmission prices online. Both policies enforce all budgets and have per-slot complexity linear in the number of coverage edges. Lookahead DPP values an update one slot ahead, and index-priced DPP uses the restricted-edge indices. An extension of lookahead DPP learns unknown link reliabilities from acknowledgments (ACKs) under the same budget guarantee.
	\item For symmetric Markov sources, which stay in their state with a fixed probability and otherwise move uniformly to another state, a closed form of the lookahead credit predicts when lookahead DPP suffices and when index-priced DPP is needed. Simulations on random networks confirm these predictions, and index-priced DPP stays close to the lower bound when updates are budget-limited.
\end{itemize}

\emph{Notation:} Bold lowercase and uppercase symbols denote vectors and matrices, respectively, and calligraphic symbols denote sets. We use $\mathbb{E}$ for expectation, $\mathbb{I}$ for an indicator, $\operatorname{conv}$ for the convex hull, and $\mathcal{D}(\mathcal{A})$ for the probability simplex on $\mathcal{A}$. The symbols $\partial$ and $\Pi_{\mathcal{L}}$ denote the concave superdifferential and the Euclidean projection onto $\mathcal{L}$, respectively.

\section{System Model and Problem Formulation}\label{sec:system}

\subsection{System Model}
\begin{figure}[htp]
    \centering
    \includegraphics[width=\columnwidth]{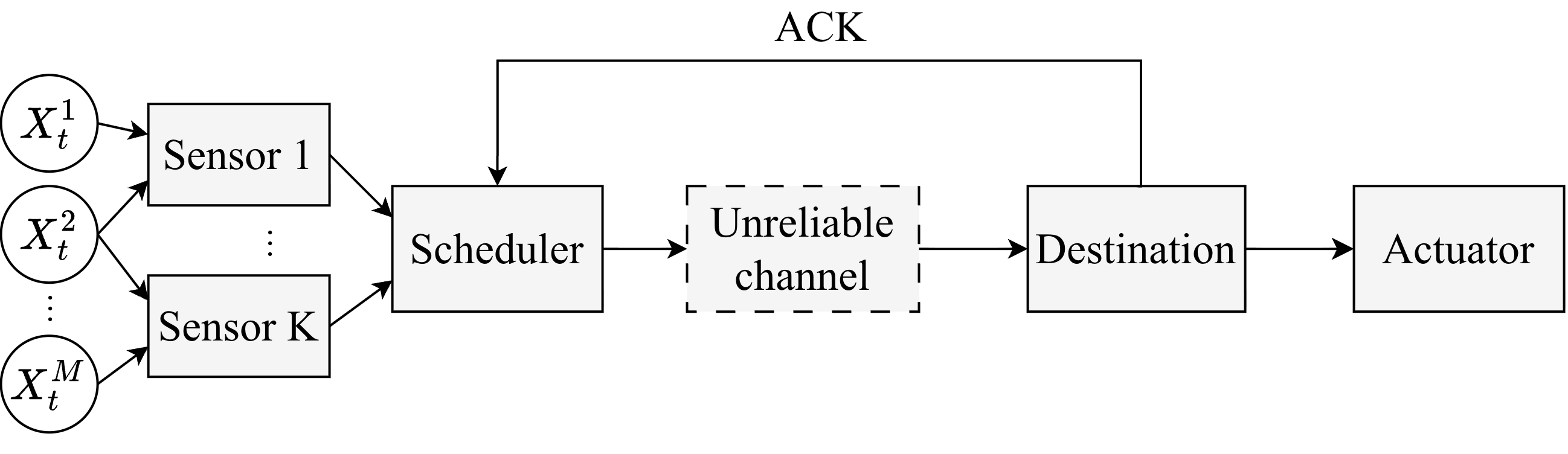}
    \caption{System model with heterogeneous sensors and overlapping coverage.}
    \label{fig:system}
\end{figure}

We consider the discrete-time system in Fig.~\ref{fig:system}, where a finite set $\mathcal{M}=\{1,\ldots,M\}$ of \emph{sources} is monitored by $K$ \emph{sensors}, indexed by $\mathcal{K}=\{1,\ldots,K\}$, and slots are indexed by $t=1,2,\ldots$. Sensor $k$ observes a nonempty coverage set $\mathcal{M}_k\subseteq\mathcal{M}$. The coverage sets may overlap and satisfy $\bigcup_k\mathcal{M}_k=\mathcal{M}$. They define the feasible source--sensor pairs, called \emph{edges}, which form the set
\begin{equation}\label{eq:sensing-graph}
\mathcal{E}=\{(k,m):k\in\mathcal{K},\ m\in\mathcal{M}_k\}.
\end{equation}
For each source $m$, define the set of covering sensors as $\mathcal{K}_m=\{k:(k,m)\in\mathcal{E}\}$. We write $M_k=|\mathcal{M}_k|$. Since $\bigcup_k\mathcal{M}_k=\mathcal{M}$, every source $m$ has $\mathcal{K}_m\neq\emptyset$. When $|\mathcal{K}_m|>1$, the same source can be updated through multiple sensors with different link reliabilities, delivery delays, and per-sensor transmission-frequency budgets.

Each source $m\in\mathcal{M}$ is a finite-state homogeneous Markov chain $\{X^m_t\}$ on $\mathcal{X}^m=\{1,\ldots,N_m\}$ with an irreducible, aperiodic transition matrix $\bm{Q}^m$, where $Q^m_{xy}=\mathbb{P}(X^m_{t+1}=y\mid X^m_t=x)$. The sources evolve independently, so their joint state forms a Markov chain whose transition kernel factorizes across sources. Since each source chain is irreducible and aperiodic, the joint source chain has the same properties.

In every slot $t$, a central scheduler selects at most one edge, that is, an action $A_t=(k_t,m_t)\in\mathcal{A}=\{(0,0)\}\cup\mathcal{E}$, where $(0,0)$ denotes the idle action. If $A_t=(k,m)$, sensor $k$ samples the current state of source $m$ and transmits the sample over its wireless link. A transmission through sensor $k$ succeeds with probability $p_s^k\in(0,1]$, so its success indicator satisfies $H_t^k\sim\mathrm{Bernoulli}(p_s^k)$. The indicators are independent across slots and sensors and independent of the source processes. Sensor $k$ has a fixed delivery delay $d_k\in\{0,1\}$. The source kernels $\{\bm{Q}^m\}$ and the delays $\{d_k\}$ are known to the scheduler.

\begin{assumption}\label{ass:info}
Before choosing $A_t$, the scheduler observes the source states $(X^m_t)_{m\in\mathcal{M}}$ through a reliable local control channel. Immediate, error-free ACKs report every delivery, so the scheduler also knows the estimates $(\hat X^m_t)_{m\in\mathcal{M}}$ at the destination.
\end{assumption}

\subsection{Reconstruction and Performance Metric}

The destination keeps the most recently delivered sample of each source as its estimate. At the beginning of slot $t$, the destination holds the estimates $(\hat X_t^m)_m$. If $A_t=(k,m)$ and the transmission succeeds, the sample $X_t^m$ is available for current-slot actuation when $d_k=0$ and arrives at the beginning of slot $t+1$ when $d_k=1$. In either case,
\begin{equation}\label{eq:recon-next}
\hat X_{t+1}^n =
\begin{cases}
X_t^m, & \text{if } A_t=(k,m),\ n=m,\ H_t^k=1,\\
\hat X_t^n, & \text{otherwise}.
\end{cases}
\end{equation}
The estimate available to the actuator in slot $t$ is
\begin{equation}\label{eq:actuation-estimate}
\tilde X_t^n =
\begin{cases}
\hat X_{t+1}^n, & \text{if } A_t=(k,n),\ d_k=0,\\
\hat X_t^n, & \text{otherwise}.
\end{cases}
\end{equation}
Source transitions between deliveries, transmission failures, and delivery delays make the actuator act on an estimate that can differ from the true state. These factors determine which errors occur, whereas the task at the actuator determines what each error costs. We therefore assign each source $m$ a cost $\delta^m:\mathcal{X}^m\times\mathcal{X}^m\to\mathbb{R}_{\geq 0}$, where $\delta^m(x,\hat x)$ is the cost of actuating on the estimate $\hat x$ when the true state is $x$, with $\delta^m(x,x)=0$, so that no cost is incurred when the estimate equals the true state. The expected CAE of action $a$ is
\begin{equation}\label{eq:cae}
c(s,a)=\mathbb{E}\Bigl[\sum_{m\in\mathcal{M}}\omega_m\delta^m\bigl(X_t^m,\tilde X_t^m\bigr)\Bigm|S_t=s,A_t=a\Bigr],
\end{equation}
where $S_t$ is the joint state defined below and $\omega_m\geq0$ is the weight of source $m$.

The local state of source $m$ is $S_t^m=(X_t^m,\hat X_t^m)\in\mathcal{S}^m=\mathcal{X}^m\times\mathcal{X}^m$, and the joint state is $S_t=(S_t^m)_{m\in\mathcal{M}}\in\mathcal{S}=\mathcal{S}^1\times\cdots\times\mathcal{S}^M$, with $|\mathcal{S}|=\prod_m N_m^2$. Since the sources evolve independently and an action changes only the estimate of the selected source, the transition kernel factorizes over sources as
\begin{equation}\label{eq:kernel}
P(s'\mid s, a) = \prod_{m\in\mathcal{M}} P^m\!\bigl(s'^m\mid s^m,a\bigr),
\end{equation}
where the local kernel is
\begin{align}\label{eq:local-kernel}
&P^m(y,\hat y\mid x,\hat x,a)\notag\\&=Q^m_{xy}\cdot
\begin{cases}
p_s^k\mathbb{I}\{\hat y=x\}+(1-p_s^k)\mathbb{I}\{\hat y=\hat x\}, & \text{if } a=(k,m),\\
\mathbb{I}\{\hat y=\hat x\}, & \text{otherwise}.
\end{cases}
\end{align}
The source moves according to $\bm{Q}^m$ regardless of the action. A success stores the sampled state $x$ while the source moves to $y$, and a failure keeps $\hat x$. Under either delay, a success stores the sample in $\hat X_{t+1}^m$ by~\eqref{eq:recon-next}, so a sensor $k$ affects the transition only through $p_s^k$, and $d_k$ affects only the current-slot CAE through~\eqref{eq:actuation-estimate}.

\subsection{Problem Formulation}\label{sec:formulation}
 
Define the global and per-sensor transmission indicators
\begin{equation}\label{eq:indicators}
f_0(A_t) = \mathbb{I}\{A_t\neq(0,0)\},\ f_k(A_t) = \mathbb{I}\{k_t=k\},\ k\in\mathcal{K}.
\end{equation}
Given a global budget $F_{\max}\in(0,1]$ on the fraction of uplink slots used and per-sensor budgets $F_{\max,k}\in(0,1]$, which bound the average transmission energy of sensor $k$ when each transmission consumes a fixed energy, the transmission frequencies must satisfy
\begin{equation}\label{eq:freq}
\bar F_{0,s}(\pi)\leq F_{\max}, \qquad \bar F_{k,s}(\pi) \leq F_{\max,k}\ \forall k\in\mathcal{K},
\end{equation}
where $\bar F_{j,s}(\pi) = \limsup_{T\to\infty}T^{-1}\sum_{t\leq T}\mathbb{E}^\pi[f_j(A_t)\mid S_1=s]$, and $s$ is omitted when the average does not depend on it. The expected Ces\`aro average of a stage function $g$ is $\lim_{T\to\infty}T^{-1}\sum_{t\leq T}\mathbb{E}^{\pi}[g(S_t,A_t)\mid S_1=s]$, when this limit exists. The action set $\mathcal{A}$ already enforces the path-wise TDMA constraint $\sum_k f_k(A_t)\leq 1$. Since each transmission uses exactly one sensor, the transmission indicators are linearly dependent,
\begin{equation}\label{eq:f0-sum}
f_0(a)=\sum_{k\in\mathcal{K}}f_k(a),\qquad a\in\mathcal{A},
\end{equation}
so $\operatorname{rank}\{f_j\}_{j=0}^{K}\leq K$, and subadditivity of $\limsup$ gives $\bar F_{0,s}(\pi)\leq\sum_{k\in\mathcal{K}}\bar F_{k,s}(\pi)$ for every policy $\pi$ and $s\in\mathcal{S}$.

Under Assumption~\ref{ass:info}, the information available to the scheduler in slot $t$ is $\mathsf{I}_t=(S_1,\ldots,S_t,A_1,\ldots,A_{t-1},H_1,\ldots,H_{t-1})$, where $H_\tau$ denotes the ACK or negative acknowledgment (NACK) outcome of the edge selected in slot $\tau$. A history-dependent randomized policy is a sequence $\pi=\{\pi_t\}$ with $\pi_t(\cdot\mid\mathsf{I}_t)\in\mathcal{D}(\mathcal{A})$. Let $\mathcal{P}$ denote the class of all such policies and $\mathcal{P}_{\mathrm{MD}}\subseteq\mathcal{P}$ the class of stationary Markov deterministic policies. The average CAE $\bar C_s(\pi)$ is defined as $\bar F_{j,s}(\pi)$ with $c(S_t,A_t)$ in place of $f_j(A_t)$.
 
\begin{definition}\label{def:cmdp}
The source--sensor scheduling problem is
\begin{equation}\label{eq:CMDP}
\mathrm{P}_{\mathrm{CMDP}}:\quad \min_{\pi\in\mathcal{P}}\ \bar C_s(\pi)\quad\text{s.t.}~\eqref{eq:freq}.
\end{equation}
\end{definition}

Let $C_s^*$ be the optimal value of~\eqref{eq:CMDP}, written $C^*$ once Theorem~\ref{thm:mixture} shows that it is independent of $s$, and let $F_{\max,0}=F_{\max}$.

\section{CMDP Formulation and Dual Analysis}\label{sec:exact}

For systems with a few sources, the joint-state CMDP can be solved exactly. We use the resulting optimal CAE to evaluate the scalable methods of Sections~\ref{sec:decomp} and~\ref{sec:dpp}.

\subsection{Structural Preliminaries}\label{sec:exact-prelim}
The positive budgets admit a strictly feasible policy. Choose $\epsilon\in(0,\min\{F_{\max}/K,\min_kF_{\max,k}\})$ and $\sigma$ such that
\begin{equation}\label{eq:slater-margin}
0<\sigma\leq \min\left\{F_{\max}-K\epsilon,\min_k(F_{\max,k}-\epsilon)\right\}.
\end{equation}
Independently of the system state, policy $\pi^{\mathrm{SA}}$ activates each sensor $k$ with probability $\epsilon$, selects a source uniformly from $\mathcal{M}_k$, and idles with the remaining probability.

\begin{lemma}\label{lem:slater-comm}
Under the assumptions of Section~\ref{sec:system}, the Markov decision process (MDP) on $\mathcal{S}$ is communicating, the chain induced by $\pi^{\mathrm{SA}}$ is irreducible and aperiodic, and
\begin{equation}\label{eq:strict-feasibility}
\bar F_j(\pi^{\mathrm{SA}})\leq F_{\max,j}-\sigma,\qquad j=0,\ldots,K.
\end{equation}
\end{lemma}

\begin{proof}
The proof is given in Appendix~\ref{app:exact}.
\end{proof}

\begin{remark}
The strict slack in Lemma~\ref{lem:slater-comm} bounds the dual multipliers and the virtual queues, and communication makes the optimal average cost independent of the initial state.
\end{remark}

\subsection{Lagrangian Relaxation}

The $K{+}1$ budgets in~\eqref{eq:CMDP} constrain long-run averages over the whole trajectory, which a per-state minimization in a Bellman equation cannot enforce, and an optimal policy can require randomization~\cite{Altman1999CMDP}. We therefore dualize the budgets with multipliers $\boldsymbol{\lambda}=(\lambda_0,\lambda_1,\ldots,\lambda_K)\in\mathbb{R}_+^{K+1}$. For fixed $\boldsymbol{\lambda}$, the \emph{inner} problem is an unconstrained MDP with a Bellman equation, and the \emph{outer} dual problem maximizes over $\boldsymbol{\lambda}$. The Lagrangian instantaneous cost is
\begin{equation}\label{eq:lagcost}
\ell^{\boldsymbol{\lambda}}(s,a) = c(s,a) + \lambda_0 f_0(a) + \sum_{k=1}^{K}\lambda_k f_k(a),
\end{equation}
and the Lagrangian average cost $\bar L^{\boldsymbol{\lambda}}_s(\pi)$ is defined as $\bar C_s(\pi)$ with $\ell^{\boldsymbol{\lambda}}$ in place of $c$. A transmission through sensor $k$ thus adds $\lambda_0+\lambda_k$ to the instantaneous cost, which motivates the following definition.

\begin{definition}\label{def:price}
For multipliers $\boldsymbol{\lambda}\in\mathbb{R}_+^{K+1}$, $\lambda_0$ is the \emph{global price} and $\lambda_k$ is the \emph{sensor price} of sensor $k\in\mathcal{K}$. The \emph{transmission price} of sensor $k$ is
\begin{equation}\label{eq:price}
\mu_k=\lambda_0+\lambda_k,
\end{equation}
which is the amount, in units of CAE, that the Lagrangian cost~\eqref{eq:lagcost} charges for each transmission through sensor $k$.
\end{definition}

The inner problem thus transmits through sensor $k$ only when the reduction in current and future CAE exceeds $\mu_k$. By subadditivity of the $\limsup$, $\bar L_s^{\boldsymbol{\lambda}}(\pi)\leq\bar C_s(\pi)+\sum_{j=0}^{K}\lambda_j\bar F_{j,s}(\pi)$, with equality when the expected Ces\`aro averages of $c$ and all $f_j$ exist. The inner problem $\mathrm{P}^{\boldsymbol{\lambda}}_{\mathrm{L}}$ has optimal value $L^*(\boldsymbol{\lambda})=\inf_{\pi\in\mathcal{P}}\bar L^{\boldsymbol{\lambda}}_s(\pi)$, and the dual objective is
\begin{equation}\label{eq:dual-objective}
D(\boldsymbol{\lambda})=L^*(\boldsymbol{\lambda})-\lambda_0F_{\max}-\sum_{k=1}^{K}\lambda_kF_{\max,k},
\end{equation}
which, by weak duality, lower-bounds the constrained optimum $C_s^*$ for every $\boldsymbol{\lambda}\geq 0$. Since $\pi^{\mathrm{SA}}$ is strictly feasible by Lemma~\ref{lem:slater-comm}, strong duality holds for this finite CMDP~\cite{Altman1999CMDP}, so
\begin{equation}\label{eq:dual-problem}
C_s^*=\sup_{\boldsymbol{\lambda}\geq0}\Bigl\{\underbrace{\inf_{\pi\in\mathcal{P}}\bar L^{\boldsymbol{\lambda}}_s(\pi)}_{\text{inner}}-\sum_{j=0}^{K}\lambda_jF_{\max,j}\Bigr\}.
\end{equation}
Because the MDP is communicating by Lemma~\ref{lem:slater-comm}, the following Bellman equation characterizes this inner problem.
 
\begin{theorem}\label{thm:bellman}
For every $\boldsymbol{\lambda}\geq 0$, $L^*(\boldsymbol{\lambda})$ is independent of the initial state, $\mathrm{P}^{\boldsymbol{\lambda}}_{\mathrm{L}}$ has an optimal policy $\pi^*_{\boldsymbol{\lambda}}\in\mathcal{P}_{\mathrm{MD}}$, and there exists a bias vector $\bm{h}^{\boldsymbol{\lambda}}$ such that
\begin{equation}\label{eq:bellman}
L^*(\boldsymbol{\lambda}) + h^{\boldsymbol{\lambda}}(s)
= \min_{a\in\mathcal{A}}\left\{
\ell^{\boldsymbol{\lambda}}(s,a)
+ \sum_{s'}P(s'\mid s,a)h^{\boldsymbol{\lambda}}(s')
\right\}.
\end{equation}
\end{theorem}
 
\begin{proof}
The proof is given in Appendix~\ref{app:exact}.
\end{proof}

The bias of Theorem~\ref{thm:bellman} values a transmission through the following edge gain.

\begin{remark}\label{rem:exact-edge-gain}
For $(k,m)\in\mathcal{E}$ and the idle action $a_0=(0,0)$, define the activation gain
\begin{align}
\Gamma_{k,m}^{\boldsymbol{\lambda}}(s)
={}&\sum_{s'}\bigl[P(s'\mid s,a_0)-P(s'\mid s,(k,m))\bigr]h^{\boldsymbol{\lambda}}(s') \notag\\
&+c(s,a_0)-c\bigl(s,(k,m)\bigr)-\lambda_0-\lambda_k.\label{eq:exact-edge-gain}
\end{align}
By~\eqref{eq:bellman}, an optimal selector can idle when $\max_{(k,m)\in\mathcal{E}}\Gamma_{k,m}^{\boldsymbol{\lambda}}(s)\leq0$ and otherwise activate a maximizing edge. The gain is the expected reduction in next-state bias plus the immediate CAE benefit minus the transmission price $\mu_k$, and the immediate benefit vanishes when $d_k=1$.
\end{remark}
 
We extend the scalar analysis in~\cite[Prop.~3]{LuoPappas2024SemAware} to the multiplier vector. For a stationary policy $\pi$, the averages $\bar C_s(\pi)$ and $\bar F_{j,s}(\pi)$ exist as limits but may depend on $s$ when the induced chain has several recurrent classes. We call a concave piecewise-affine function piecewise-linear concave (PWLC) and write $\bar{\bm{F}}_s(\pi)=(\bar F_{j,s}(\pi))_{j=0}^{K}$. A policy $\pi\in\mathcal{P}_{\mathrm{MD}}$ is \emph{active} at $\boldsymbol\lambda$ if it attains the minimum in~\eqref{eq:pwlc-envelope} below, and the superdifferential of a concave function $\phi$ is $\partial\phi(\boldsymbol\lambda)=\{\bm g:\phi(\boldsymbol\lambda')\leq\phi(\boldsymbol\lambda)+\langle\bm g,\boldsymbol\lambda'-\boldsymbol\lambda\rangle,\ \forall\boldsymbol\lambda'\}$.

\begin{theorem}\label{thm:pwlc-vector}
Let $s\in\mathcal{S}$. For every $\boldsymbol{\lambda}\geq0$,
\begin{equation}\label{eq:pwlc-envelope}
L^*(\boldsymbol{\lambda})=\min_{\pi\in\mathcal{P}_{\mathrm{MD}}}\Bigl\{\bar C_s(\pi)+\sum_{j=0}^{K}\lambda_j\bar F_{j,s}(\pi)\Bigr\}.
\end{equation}
The functions $L^*$ and $D$ are PWLC, and $L^*$ is nondecreasing in every $\lambda_j$. With $L^*$ extended to $\mathbb{R}^{K+1}$ by the right-hand side (R.H.S.) of~\eqref{eq:pwlc-envelope}, every $\boldsymbol{\lambda}\in\mathbb{R}^{K+1}$ satisfies
\begin{equation}\label{eq:superdiff}
\partial L^*(\boldsymbol{\lambda})=\operatorname{conv}\bigl\{\bar{\bm{F}}_s(\pi):\pi\text{ active at }\boldsymbol{\lambda}\bigr\}.
\end{equation}
\end{theorem}
 
\begin{proof}
The proof is given in Appendix~\ref{app:exact}.
\end{proof}

Subtracting the budgets from these frequencies gives supergradients of $D$, so $D$, unlike $L^*$, can decrease along a coordinate. The extension matters at boundary points of $\mathbb{R}_+^{K+1}$, where the superdifferential of the restriction of $L^*$ would also contain $\bm g+\nu\bm e_j$ for every supergradient $\bm g$, every $j$ with $\lambda_j=0$, and $\nu\geq0$. Proposition~\ref{prop:vis} uses~\eqref{eq:superdiff} at such points.

The inner problem prices transmissions but does not enforce the budgets, so an inner-optimal policy can exceed a budget, even at an optimal $\boldsymbol{\lambda}$. The frequencies $\bar{\bm{F}}_s(\pi)$ of deterministic policies change in steps as $\boldsymbol{\lambda}$ varies. When a budget lies between two steps, one inner-optimal policy exceeds it and another leaves part of it unused, and the constrained optimum mixes inner-optimal policies. To characterize such mixtures, we use the occupation-measure linear program (LP) of multichain models~\cite{Altman1999CMDP}. For $\pi\in\mathcal{P}_{\mathrm{MD}}$ with a recurrent class $\mathcal{R}$, let $\bar C(\pi;\mathcal{R})$ and $\bar F_j(\pi;\mathcal{R})$ be the average CAE and transmission frequencies of $\pi$ when $S_1\in\mathcal{R}$.

\begin{theorem}\label{thm:mixture}
Under the assumptions of Section~\ref{sec:system}, $C_s^*$ is independent of $s$. There exist $\pi^*_i\in\mathcal{P}_{\mathrm{MD}}$, recurrent classes $\mathcal{R}_i$ of $\pi^*_i$, and weights $q_i\geq0$ with $\sum_{i=0}^{K}q_i=1$ such that
\begin{equation}\label{eq:mixture}
C^*=\sum_{i=0}^{K} q_i\bar C(\pi^*_i;\mathcal{R}_i),\ \sum_{i=0}^{K} q_i\bar F_j(\pi^*_i;\mathcal{R}_i)\leq F_{\max,j}\,\forall j,
\end{equation}
and the policy that selects $i$ with probability $q_i$ at $t=1$, follows $\pi^{\mathrm{SA}}$ until the first visit to $\mathcal{R}_i$, and then follows $\pi_i^*$ attains $C^*$ and satisfies~\eqref{eq:freq} from every initial state.
\end{theorem}
 
\begin{proof}
The proof is given in Appendix~\ref{app:exact}.
\end{proof}
Theorem~\ref{thm:mixture} shows that the constrained optimum is always attained, and by a simple policy. At $t=1$, the policy randomly picks one of at most $K{+}1$ deterministic stationary policies and then follows it. Mixing is needed because one deterministic policy can exceed a budget while another leaves it partly unused. The optimal CAE $C^*$ is the same from every initial state. More precisely, at most $r{+}1$ policies are needed, where $r$ is the rank of the transmission indicators whose budgets bind at an optimal vertex of the occupation-measure LP~\eqref{eq:occupation-lp}, and $r\leq K$ by~\eqref{eq:f0-sum}.

\subsection{Transmission Prices and the Degenerate Dual Direction}\label{sec:dual-geometry}

Since $f_0=\sum_{k\in\mathcal{K}}f_k$ by~\eqref{eq:f0-sum}, the scheduler sees the multipliers only through the transmission prices $\mu_k$, $k\in\mathcal{K}$, of Definition~\ref{def:price}. Raising $\lambda_0$ by $t$ and lowering every $\lambda_k$ by $t$, a shift along $\bm{d}=(1,-1,\ldots,-1)\in\mathbb{R}^{K+1}$, leaves every $\mu_k$ and hence every scheduling decision unchanged. Only the budget term of the dual objective changes along $\bm{d}$, at the rate $\kappa=\sum_{k\in\mathcal{K}}F_{\max,k}-F_{\max}$.

\begin{proposition}\label{prop:effective-price}
Let $t\in\mathbb{R}$ and $\boldsymbol{\lambda},\boldsymbol{\lambda}+t\bm{d}\geq0$. Then:
\begin{enumerate}
\item For all $(s,a)\in\mathcal{S}\times\mathcal{A}$,
\begin{equation}\label{eq:effective-price}
\ell^{\boldsymbol{\lambda}}(s,a)=c(s,a)+\sum_{k\in\mathcal{K}}\mu_k f_k(a),
\end{equation}
and $L^*(\boldsymbol{\lambda}+t\bm{d})=L^*(\boldsymbol{\lambda})$.
\item The dual objective satisfies
\begin{equation}\label{eq:dual-shift}
D(\boldsymbol{\lambda}+t\bm{d})=D(\boldsymbol{\lambda})+t\,\kappa .
\end{equation}
\item Every dual maximizer $\boldsymbol{\lambda}^*$ has $\min_k\lambda_k^*=0$ if $\kappa>0$ and $\lambda_0^*=0$ if $\kappa<0$. If $\kappa=0$, some maximizer has $\lambda_0^*=0$.
\end{enumerate}
\end{proposition}

\begin{proof}
The proof is given in Appendix~\ref{app:exact}.
\end{proof}
Proposition~\ref{prop:effective-price} has two practical consequences. First, the inner MDP and the source decomposition in Section~\ref{sec:decomp} depend on $\boldsymbol{\lambda}$ only through the $K$ transmission prices $\mu_k$, and $D$ can be evaluated along $\bm{d}$ without solving the inner MDP again. Second, the sign of $\kappa$ shows which budget is redundant. If $\kappa\leq0$, the per-sensor budgets already imply the global one, since $\bar F_{0,s}(\pi)\leq\sum_k\bar F_{k,s}(\pi)\leq\sum_kF_{\max,k}\leq F_{\max}$. If $\kappa>0$, the global budget can bind even though $f_0=\sum_kf_k$.

The dual search runs over the unbounded set $\mathbb{R}_+^{K+1}$, so we first show that $D$ attains its maximum and that every maximizer lies in a bounded set. The bound comes from $\pi^{\mathrm{SA}}$. Since it leaves slack $\sigma$ in every budget, $D(\boldsymbol{\lambda})\leq\bar C(\pi^{\mathrm{SA}})-\sigma\sum_j\lambda_j$, which falls below $D(\bm{0})\geq0$ once $\sum_j\lambda_j$ exceeds $\bar C(\pi^{\mathrm{SA}})/\sigma$.

\begin{lemma}\label{lem:lambda-bound}
For $\sigma>0$ and $\pi^{\mathrm{SA}}$ of Lemma~\ref{lem:slater-comm}, let $\Lambda_{\max}=\bar C(\pi^{\mathrm{SA}})/\sigma$. Then $D$ attains its maximum on $\mathbb{R}_+^{K+1}$, and every maximizer $\boldsymbol{\lambda}^*$ satisfies
\begin{equation}\label{eq:lambda-bound}
\sum_{j=0}^{K}\lambda_j^*\;\leq\;\frac{\bar C(\pi^{\mathrm{SA}})-C^*}{\sigma}\;\leq\;\Lambda_{\max}.
\end{equation}
\end{lemma}

\begin{proof}
The proof is given in Appendix~\ref{app:exact}.
\end{proof}

By Lemma~\ref{lem:lambda-bound}, the dual problem $\sup_{\boldsymbol{\lambda}\geq 0}D(\boldsymbol{\lambda})$ can be restricted without loss of optimality to the compact simplex $\mathcal{L}=\{\boldsymbol{\lambda}\in\mathbb{R}_+^{K+1}:\|\boldsymbol{\lambda}\|_1\leq\Lambda_{\max}\}$, which requires no knowledge of $C^*$.

\subsection{Finite-Time Dual Search}\label{sec:dsg}

Strong duality and Lemma~\ref{lem:lambda-bound} reduce the computation of $C^*$ to maximizing the concave function $D$ over $\mathcal{L}$, and the policies returned by the inner solves along the way can be mixed into a feasible policy as in Theorem~\ref{thm:mixture}. We give two searches, both of which call~\eqref{eq:bellman} as an oracle. The first takes projected subgradient steps and bounds the dual gap after any number of iterations. The second uses the piecewise-affine structure of Theorem~\ref{thm:pwlc-vector} to maximize $D$ exactly along one coordinate at a time, which suits a small $K$.

The first search is projected dual subgradient ascent~\cite{Nesterov2018Lectures} on $\mathcal{L}$, the dual subgradient method (DSG). For $N\geq1$ iterations, at iterate $\boldsymbol{\lambda}^n$, solve~\eqref{eq:bellman} for a deterministic optimum $\pi^{\boldsymbol{\lambda}^n}\in\mathcal{P}_{\mathrm{MD}}$ with a recurrent class $\mathcal{R}^n$. Choosing the initial state in $\mathcal{R}^n$ in~\eqref{eq:superdiff} gives the supergradient
\begin{equation}\label{eq:supergrad}
\bm{g}^n=\bigl(\bar F_j(\pi^{\boldsymbol{\lambda}^n};\mathcal{R}^n)-F_{\max,j}\bigr)_{j=0}^{K}\in\partial D(\boldsymbol{\lambda}^n),
\end{equation}
whose frequencies follow from the stationary distribution on $\mathcal{R}^n$ and which satisfies $\|\bm{g}^n\|_\infty\leq1$. The projected ascent step is
\begin{equation}\label{eq:dsg-step}
\boldsymbol{\lambda}^{n+1}=\Pi_{\mathcal{L}}\bigl(\boldsymbol{\lambda}^n+\eta\,\bm{g}^n\bigr),\qquad \eta=\frac{\Lambda_{\max}}{\sqrt{(K+1)N}},
\end{equation}
where $\Pi_{\mathcal{L}}$ projects onto $\mathcal{L}$.

\begin{proposition}\label{prop:dsg}
For $N\geq 1$, DSG~\eqref{eq:dsg-step} from $\boldsymbol{\lambda}^0=\bm{0}$ satisfies $\max_{0\leq n<N}D(\boldsymbol{\lambda}^n)\geq D^*-\Lambda_{\max}\sqrt{(K+1)/N}$, where $D^*=\sup_{\boldsymbol{\lambda}\geq 0}D(\boldsymbol{\lambda})$.
\end{proposition}

\begin{proof}
The proof is given in Appendix~\ref{app:exact}.
\end{proof}

Proposition~\ref{prop:dsg} controls the best dual lower bound after $N$ iterations. After the last iteration, DSG recovers a feasible policy with a recovery LP, which minimizes CAE over weights on the collected policy--recurrent-class components $(\pi^{\boldsymbol{\lambda}^n},\mathcal{R}^n)$, subject to the budgets and normalization. If this LP is feasible, an extreme solution $\widehat\pi$ uses at most $K{+}1$ components and is implemented as in Theorem~\ref{thm:mixture}. Otherwise, DSG returns $\widehat\pi=\pi^{\mathrm{SA}}$. The CAE of $\widehat\pi$ and the best dual value $\max_{n<N}D(\boldsymbol{\lambda}^n)$ bound $C^*$ from above and below.

Since deterministic policies can be multichain, the exact oracle uses multichain policy iteration or an average-cost LP~\cite[Ch.~9]{Puterman1994}. With $T_{\mathrm{in}}$ the cost of one inner solve, DSG costs $O(NT_{\mathrm{in}})$, and a dense Bellman sweep costs $O(|\mathcal{S}|^2|\mathcal{A}|)$.

DSG may need many iterations, each of which solves the joint-state MDP. The second search, the vector intersection search (VIS), extends the scalar Insec-RVI of~\cite{LuoPappas2024SemAware} and maximizes $D$ exactly along one coordinate at a time. For a coordinate $j$ and fixed $\boldsymbol\lambda_{-j}\geq0$ with $\sum_{i\neq j}\lambda_i\leq\Lambda_{\max}$, let $r_j=\Lambda_{\max}-\sum_{i\neq j}\lambda_i$, and let $\varphi(u)$ be the value of $D$ with $\lambda_j=u\in[0,r_j]$. For every deterministic policy--recurrent-class pair $(\pi,\mathcal{R})$, let $g_i(\pi;\mathcal{R})=\bar F_i(\pi;\mathcal{R})-F_{\max,i}$ and define the line
\begin{equation}\label{eq:coordinate-line}
\psi_{\pi,\mathcal{R}}(u)=\bar C(\pi;\mathcal{R})+\sum_{i\neq j}\lambda_ig_i(\pi;\mathcal{R})+u\,g_j(\pi;\mathcal{R}).
\end{equation}
By Theorem~\ref{thm:pwlc-vector}, $\varphi$ is the minimum of these finitely many lines, and a solve of~\eqref{eq:bellman} at $\lambda_j=t$ returns a line that touches $\varphi$ at $t$. The coordinate update keeps two returned lines that bracket the maximizer, one with $g_j>0$ and one with $g_j\leq0$, and solves at their intersection, replacing one of them by the returned line, until $\varphi$ attains both lines there. That intersection is the smallest maximizer of $\varphi$. VIS starts from $\boldsymbol{\lambda}=\bm{0}$, cycles over $j=0,\ldots,K$, and stops when a full cycle moves no coordinate or raises $D$ by less than a tolerance $\xi>0$. It then recovers $\widehat\pi$ with the recovery LP of DSG. A pair $(\pi,\mathcal{R})$ is inner-optimal at $\boldsymbol{\lambda}$ if $\bar C(\pi;\mathcal{R})+\sum_j\lambda_j\bar F_j(\pi;\mathcal{R})=L^*(\boldsymbol{\lambda})$.

\begin{proposition}\label{prop:vis}
Let $\bar P_j$ uniformly bound the number of lines~\eqref{eq:coordinate-line} that touch $\varphi$ in the coordinate-$j$ updates of VIS, and let $\boldsymbol{\lambda}^\dagger$ be the output of VIS. Then:
\begin{enumerate}
\item $D$ is nondecreasing along the iterates, each coordinate update uses at most $\bar P_j+2$ inner solves, and VIS stops after at most $\lceil(C^*-D(\bm{0}))/\xi\rceil+1$ cycles.
\item If the final cycle moves no coordinate, then $\boldsymbol{\lambda}^\dagger$ is a coordinatewise maximizer of $D$ on $\mathbb{R}_+^{K+1}$.
\item If, in addition, all inner-optimal pairs at $\boldsymbol{\lambda}^\dagger$ have equal frequencies, then $D(\boldsymbol{\lambda}^\dagger)=C^*$.
\end{enumerate}
\end{proposition}

\begin{proof}
The proof is given in Appendix~\ref{app:exact}.
\end{proof}
With $L^*$ extended to $\mathbb{R}^{K+1}$ as in Theorem~\ref{thm:pwlc-vector}, the condition of part~3) makes $D$ differentiable at $\boldsymbol{\lambda}^\dagger$, so coordinatewise optimality implies global optimality.

\section{Source Decomposition and Index Policies}\label{sec:decomp}
 
The joint state space has $\prod_mN_m^2$ states, so the exact methods of Section~\ref{sec:exact} apply only to a few sources. This section relaxes the per-slot coupling among sources, which separates the inner problem into one sensor-choice MDP per source. The relaxation yields three results that the rest of the paper builds on. Its optimal value bounds $C^*$ from below at any scale. Its source-level problems show how reliability, delay, and source dynamics determine which sensor should serve a source. Its restricted-edge indices rank edges from source-local information, and activating only the highest-ranked edge restores TDMA feasibility, which Section~\ref{sec:dpp} combines with online prices.
 
\subsection{Source-Level Decomposition with Sensor-Choice Actions}

The TDMA constraint which lets at most one edge transmit per slot, is the only per-slot coupling among sources. We relax it in an auxiliary model, in which every source chooses its own local action in every slot, several transmissions may use the same sensor, and each transmission has an independent hypothetical channel outcome. The budgets stay as average constraints with the prices of Section~\ref{sec:exact}. Every TDMA policy is also a policy of the auxiliary model, so the relaxation can only lower the optimal cost.

For source $m$, define the local action $a^m_t\in\mathcal{K}_m\cup\{0\}$, where $a^m_t=k$ means that source $m$ is sampled and transmitted through sensor $k$, and $a^m_t=0$ denotes idling source $m$. Define the source-level instantaneous cost
\begin{equation}\label{eq:sourcecost}
c_m(s^m,a^m)=\omega_m\mathbb{E}\bigl[\delta^m\bigl(X_t^m,\tilde X_t^m\bigr)\mid S_t^m=s^m\bigr],
\end{equation}
where $\tilde X^m_t(a^m,H_t)$ is understood as in~\eqref{eq:actuation-estimate} with $A_t=(a^m,m)$ when $a^m\in\mathcal{K}_m$ and as $\hat X^m_t$ when $a^m=0$, and the edge-activation indicator is $g_{k,m}(a^m)=\mathbb{I}\{a^m=k\}$ for $(k,m)\in\mathcal{E}$. The auxiliary model uses the vector action $(a^1,\ldots,a^M)$. The total activation count is additively separable as $\sum_m\sum_{k\in\mathcal{K}_m} g_{k,m}(a^m)$, and the activation count of sensor $k$ is $\sum_{m\in\mathcal{M}_k}g_{k,m}(a^m)$.
 
For $\boldsymbol{\lambda}\geq0$, let $\bar L^{\boldsymbol{\lambda}}_{\mathrm{rel}}(\pi)$ denote the Lagrangian average cost of a policy $\pi$ in the auxiliary model, where each activation of edge $(k,m)$ pays the global price $\lambda_0$ and the sensor price $\lambda_k$, and the dependence on the initial state is omitted. For a source policy $\pi^m$, let $\bar C_m(\pi^m)$ be the average of~\eqref{eq:sourcecost} and $\bar G_{k,m}(\pi^m)=\limsup_T\frac{1}{T}\sum_t\mathbb{E}^{\pi^m}[g_{k,m}(a^m_t)]$.

\begin{theorem}\label{thm:decomp}
For $\boldsymbol{\lambda}\geq0$, stationary $\pi^m$, and $\pi=\prod_m\pi^m$,
\begin{equation}\label{eq:decomp-cost}
\bar L^{\boldsymbol{\lambda}}_{\mathrm{rel}}(\pi)
= \sum_{m=1}^{M}\Bigl[
\bar C_m(\pi^m)
+\sum_{k\in\mathcal{K}_m}\mu_k\bar G_{k,m}(\pi^m)
\Bigr],
\end{equation}
and the minimum of $\bar L^{\boldsymbol{\lambda}}_{\mathrm{rel}}$ over all auxiliary-model policies equals the sum of the optimal values of the source MDPs
\begin{equation}\label{eq:subcmdp}
\inf_{\pi^m}\Bigl\{\bar C_m(\pi^m)+\sum_{k\in\mathcal{K}_m}\mu_k\bar G_{k,m}(\pi^m)\Bigr\},\quad m\in\mathcal{M}.
\end{equation}
\end{theorem}
 
\begin{proof}
The proof is given in Appendix~\ref{app:decomp}.
\end{proof}
 
Theorem~\ref{thm:decomp} replaces one MDP on $\prod_mN_m^2$ states by $M$ source MDPs, each with $N_m^2$ states and $|\mathcal{K}_m|+1$ actions. Let $L_m^*(\boldsymbol{\lambda})$ denote the optimal value of~\eqref{eq:subcmdp}. As the auxiliary model contains every TDMA policy, every $\boldsymbol{\lambda}\geq0$ satisfies
\begin{equation}\label{eq:relaxed-bound}
D_{\mathrm{rel}}(\boldsymbol{\lambda})
=\sum_m L_m^*(\boldsymbol{\lambda})
-\sum_{j=0}^{K}\lambda_jF_{\max,j}
\leq D(\boldsymbol{\lambda})\leq C^*.
\end{equation}
The largest such bound can be computed by the dual searches of Section~\ref{sec:dsg} with source-level solves, at cost $O(\sum_mT_m)$ per iteration, where $T_m$ is the cost of one source-level solve.

\subsection{Delay--Reliability Tradeoff}\label{sec:delay-rel}

The sensor-choice subproblems make the effect of overlapping coverage explicit: when two sensors cover the same source, reliability and delay alone do not determine which sensor is preferable. To isolate this tradeoff from the transmission budgets, we compare two always-sample policies and show how source dynamics affect their relative costs. Fix a source $m$ and let $\boldsymbol{\pi}^m=(\pi_j^m)_{j\in\mathcal{X}^m}$ be the stationary distribution of $\bm{Q}^m$. For $p\in(0,1]$, define the steady-state cost of the stored estimate under always-sampling and the update resolvent
\begin{align}
\bar\delta^m(p) &= \lim_{t\to\infty}\mathbb{E}\!\left[\delta^m(X_t^m,\hat X_t^m)\right],\label{eq:steady-mismatch}\\
\bm{R}_m(p) &= p\bm{Q}^m\bigl[\bm{I}-(1-p)\bm{Q}^m\bigr]^{-1},\label{eq:refresh-resolvent}
\end{align}
where $\hat X^m$ is updated in every slot with Bernoulli$(p)$ success.

\begin{proposition}\label{prop:delay-rel}
For every $p\in(0,1]$ and every initial state, the limit in~\eqref{eq:steady-mismatch} exists and
\begin{equation}\label{eq:steady-mismatch-explicit}
\bar\delta^m(p)=\sum_{j\in\mathcal{X}^m}\pi_j^m\sum_{x\in\mathcal{X}^m}[\bm{R}_m(p)]_{jx}\delta^m(x,j).
\end{equation}
If $k_1,k_2\in\mathcal{K}_m$ satisfy $(p_s^{k_1},d_{k_1})=(p_1,0)$ and $(p_s^{k_2},d_{k_2})=(p_2,1)$ with $0<p_1\leq p_2\leq 1$, and $\pi_i^\infty$ activates edge $(k_i,m)$ in every slot, $i=1,2$, then
\begin{align}
\bar C_m(\pi_1^\infty) &= \omega_m(1-p_1)\,\bar\delta^m(p_1),\label{eq:Ck1}\\
\bar C_m(\pi_2^\infty) &= \omega_m\,\bar\delta^m(p_2).\label{eq:Ck2}
\end{align}
\end{proposition}

\begin{proof}
The proof is given in Appendix~\ref{app:decomp}.
\end{proof}

Proposition~\ref{prop:delay-rel} separates the value of a successful update for current-slot actuation from its effect on the stored estimate.

\begin{remark}\label{rem:mixing}
The comparison in Proposition~\ref{prop:delay-rel} depends on the whole function $\bar\delta^m(p)$ in~\eqref{eq:steady-mismatch}, which combines the source dynamics with the CAE. A more reliable link updates the stored estimate more often, while a zero-delay link can also correct the current actuation. When the current state remains informative for future actuation, the benefit of more frequent updates can outweigh the delay penalty, whereas rapid changes can reduce or reverse that benefit. Thus, sensor preference must account for the transition law and the cost of each estimation error, together with reliability and delay.
\end{remark}

Proposition~\ref{prop:delay-rel} compares two fixed policies without budgets. We next derive the optimal priced choice among all covering sensors at every state of a source.

\subsection{General Source-Level Activation Gains}\label{sec:source-gains}

For fixed prices, the source problem in Theorem~\ref{thm:decomp} has priced stage cost $\ell_m^{\boldsymbol{\lambda}}(s^m,a^m)=c_m(s^m,a^m)+\sum_{k\in\mathcal{K}_m}\mu_k g_{k,m}(a^m)$, where $\mu_k$ is the transmission price of Definition~\ref{def:price}. Its optimal average cost is $L_m^*(\boldsymbol{\lambda})$. For a bias vector $\bm{h}_m^{\boldsymbol{\lambda}}$ of the source Bellman equation and $s^m=(x,\hat x)$, define the expected bias reduction after a successful update
\begin{equation}
b_m^{\boldsymbol{\lambda}}(x,\hat x)
=\sum_{y\in\mathcal{X}^m}Q^m_{xy}
\bigl[h_m^{\boldsymbol{\lambda}}(y,\hat x)-h_m^{\boldsymbol{\lambda}}(y,x)\bigr].
\end{equation}
This reduction can be negative. The following proposition separates the current and future cost reductions of each sensor for any number of source states and covering sensors and any admissible CAE matrix.

\begin{proposition}\label{prop:source-gains}
Fix $m$ and $\boldsymbol{\lambda}\geq0$. The source Bellman equation admits a bias vector $\bm{h}_m^{\boldsymbol{\lambda}}$, and at $s^m=(x,\hat x)$ the activation gain of sensor $k\in\mathcal{K}_m$ relative to idling is
\begin{align}
\Gamma_{k,m}^{\boldsymbol{\lambda},\mathrm{loc}}(x,\hat x)
={}&p_s^k\bigl[\omega_m(1-d_k)\delta^m(x,\hat x) \notag\\
&\qquad+b_m^{\boldsymbol{\lambda}}(x,\hat x)\bigr]-\mu_k.\label{eq:source-activation-gain}
\end{align}
A stationary deterministic policy that maximizes these gains over $\mathcal{K}_m$ and a zero-gain idle action is optimal.
\end{proposition}

\begin{proof}
The proof is given in Appendix~\ref{app:decomp}.
\end{proof}

In~\eqref{eq:source-activation-gain}, the same continuation term applies to every covering sensor because a successful transmission stores the same sampled state. \emph{Reliability scales the immediate and continuation terms, whereas a one-slot delivery delay removes the current-slot benefit.} The bias retains future choices among all covering sensors, so approximating it can change the preferred sensor.

\subsection{Restricted-Edge Indices}\label{sec:cov-index}

Proposition~\ref{prop:source-gains} tells each source whether and through which sensor to transmit at given prices, but TDMA allows only one edge per slot, so the edges of different sources must be ranked. We rank them by indices computed from source-local information, in place of the joint bias gains in Remark~\ref{rem:exact-edge-gain}. A source covered by several sensors has multiple active actions, so an exact index analysis would require a multi-action indexability result~\cite{Hodge2015MultiAction}. We instead treat each edge $(k,m)$ as a separate binary-action problem, in which source $m$ is either sent through sensor $k$ or idles. Following the restless-bandit literature~\cite{Whittle1988RestlessBandits}, we call it a \emph{project}. It is~\eqref{eq:subcmdp} with $\lambda_0=\lambda_k=0$ and actions $\{0,k\}$, and it collects a subsidy $\nu\in\mathbb{R}$ in every slot in which source $m$ idles.

\begin{definition}\label{def:whittle}
The \emph{passive set} $\mathcal{S}^{\mathrm{pas}}_{k,m}(\nu)$ of project $(k,m)$ collects the states at which idling attains the minimum in its Bellman equation with subsidy $\nu$. The project is \emph{indexable} if $\mathcal{S}^{\mathrm{pas}}_{k,m}(\nu)$ is nondecreasing in $\nu$, and its \emph{restricted-edge index} at $s^m$ is then
\begin{equation}\label{eq:whittle-def}
W_{k,m}(s^m)=\inf\{\nu\in\mathbb{R}:s^m\in\mathcal{S}^{\mathrm{pas}}_{k,m}(\nu)\},
\end{equation}
with $\inf\emptyset=+\infty$.
\end{definition}
Thus $W_{k,m}(s^m)$ is the smallest subsidy that makes idling optimal at $s^m$, which measures the long-run value of an update through sensor $k$ in that state. The prices enter through the \emph{net index} $\widehat W_{k,m}(s^m)=W_{k,m}(s^m)-\mu_k$. The index policy activates, in every slot, the edge with the largest nonnegative net index,
\begin{equation}\label{eq:wip-multi}
\hat A_t\in\arg\!\max_{\substack{(k,m)\in\mathcal{E}\\\widehat W_{k,m}(S_t^m)\geq0}}\widehat W_{k,m}(S_t^m),
\end{equation}
and idles if no net index is nonnegative.

AoI and AoII indices exploit monotone age penalties and threshold policies~\cite{Maatouk2021WhittleAoI,Tang2021WhittleCostAoI,Kriouile2021AoIIMarkov}. \emph{A general CAE can lack this monotone structure, so indexability must be verified for each restricted project and the index must be computed numerically.} To see what the index measures, we give a closed-form renewal approximation that exposes its immediate and next-slot terms, the terms that the lookahead credit of Section~\ref{sec:dpp} also uses. Define the one-step \emph{reset benefit}
\begin{equation}\label{eq:block-reset-benefit}
\Delta^m(x,\hat x)=\sum_{y\in\mathcal{X}^m}Q^m_{xy}\bigl(\delta^m(y,\hat x)-\delta^m(y,x)\bigr),
\end{equation}
the expected next-slot cost reduction from replacing the stale estimate $\hat x$ by the current state $x$. Unlike $b_m^{\boldsymbol{\lambda}}$ in Proposition~\ref{prop:source-gains}, $\Delta^m(x,\hat x)$ accounts only for the next actuation cost. The next approximation combines it with the immediate mismatch cost and the persistence of failed transmissions.

\begin{definition}\label{def:renewal-idx}
The \emph{renewal-approximation index} of edge $(k,m)$ at $s^m=(x,\hat x)$ is
\begin{equation}\label{eq:closed-form-idx}
W^{\mathrm{ra}}_{k,m}(s^m) =
\frac{\omega_m p_s^k\bigl[(1-d_k)\delta^m(x,\hat x)+d_k\Delta^m(x,\hat x)\bigr]}
{1-(1-p_s^k)Q^m_{\hat x\hat x}}.
\end{equation}
\end{definition}

Expression~\eqref{eq:closed-form-idx} credits a zero-delay success with $\delta^m(x,\hat x)$, a delayed success with $\Delta^m(x,\hat x)$, and failed attempts through a geometric factor, thereby separating the immediate value of latency from the renewal value of reliability. It omits post-success continuation value, delayed reset value beyond one slot, and the exact mismatch evolution during failures. Section~\ref{sec:num-index} illustrates how omitted continuation value distorts priorities for persistent sources. For a uniform mismatch cost $\delta^m(x,\hat x)=D_m\mathbb{I}\{x\neq\hat x\}$, $\Delta^m(x,\hat x)=D_m(Q^m_{xx}-Q^m_{x\hat x})$, which is negative when a transition to the stored estimate is more likely than remaining in the sampled state, so a delayed update can then raise the next actuation cost.

The index policy is asymptotically optimal when coverage does not overlap. Without overlapping coverage, each source $m$ has a single covering sensor $k(m)$ and is a binary restless project. Fix the sensor prices $\lambda_k$ and a budget of $B_M$ activations per slot. Let $J_M^{\mathrm{hard}}$ and $J_M^{\mathrm{rel}}$ be the optimal average costs with stage cost $\sum_m[c_m+\lambda_{k(m)}g_{k(m),m}]$ under this budget and under its time-average relaxation, respectively. Let $J_M^{\mathrm{ind}}$ be the average cost, under the same stage cost, of the index policy that activates up to $B_M$ edges in decreasing order of nonnegative net index.

\begin{corollary}\label{cor:nonoverlap}
Suppose that $\mathcal{K}_m=\{k(m)\}$ for all $m$, that the sources form finitely many classes whose sizes grow proportionally with $M$, and that $B_M/M\to b\in(0,1)$. Suppose also that every restricted project is indexable with finite indices, $\lambda_0$ maximizes $\sum_mL_m^*(\boldsymbol{\lambda})-\lambda_0B_M$ over $\lambda_0\geq0$, index ties are resolved consistently with an optimal relaxed allocation, and the empirical state--action proportions under the index policy converge in stationarity to an optimal relaxed occupation vector as $M\to\infty$. Then
\begin{equation}\label{eq:index-asymptotic}
\lim_{M\to\infty}\frac{J_M^{\mathrm{ind}}-J_M^{\mathrm{hard}}}{M}=0.
\end{equation}
\end{corollary}

\begin{proof}
The proof is given in Appendix~\ref{app:decomp}.
\end{proof}

The price $\lambda_0$ in Corollary~\ref{cor:nonoverlap} is an optimal multiplier for the time-average budget (see the proof in Appendix~\ref{app:decomp}).

The indices decide which edge to serve, and the prices decide whether serving it is worth its share of the budgets. Selecting the highest-priority edge restores the per-slot TDMA restriction, but the long-run sensor frequencies can then differ from those of the relaxed solution, so the index policy~\eqref{eq:wip-multi} with fixed relaxation prices can violate the original budgets. Section~\ref{sec:dpp} keeps the indices and sets the prices online from actual transmissions.
 
\section{Online Scheduling with Budget Guarantees}\label{sec:dpp}
 
\emph{An update is preferable to idling when its immediate and future CAE benefits exceed its transmission price.} Section~\ref{sec:decomp} estimates the benefits by indices but fixes the prices offline, which can violate the budgets. DPP control~\cite{Neely2010Stochastic} instead sets the prices online with one virtual queue per budget, which grows when transmissions exceed the budget and shrinks otherwise. The budgets then hold for any bounded benefit estimate, so the remaining question is how to estimate the benefit. We first use a one-step lookahead, which needs neither restricted-edge indices nor their indexability and evaluates the benefit in $O(|\mathcal{E}|)$ time per slot after preprocessing.

\subsection{Lookahead DPP with Known Link Reliabilities}\label{sec:dpp-known}

Let $\bm{z}_t=(Z_0(t),\ldots,Z_K(t))$ collect the global and per-sensor virtual queues. Their updates are
\begin{align}
Z_0(t+1) &= \max\{Z_0(t)-F_{\max},0\}+f_0(A_t),\label{eq:queue-global}\\
Z_k(t+1) &= \max\{Z_k(t)-F_{\max,k},0\}+f_k(A_t),\ k\in\mathcal{K}.\label{eq:queue-local}
\end{align}

For $d_k=1$, the current-slot CAE equals that of idling because $\tilde X_t^m=\hat X_t^m$, so a myopic penalty gives a delayed transmission no CAE benefit but charges its price. We therefore add the expected next-slot CAE under an idle continuation and define the \emph{one-step-lookahead CAE} of action $a\in\mathcal{A}$ at state $S_t$ as
\begin{equation}\label{eq:lookahead-cost}
\tilde c_t(a) = c(S_t,a) + \mathbb{E}\bigl[c\bigl(S_{t+1},(0,0)\bigr)\mid S_t, A_t=a\bigr].
\end{equation}
Given a control parameter $V\geq 0$, in slot $t$ the \emph{lookahead DPP} policy chooses
\begin{equation}\label{eq:dpprule}
A_t^* \in \arg\!\min_{a\in\mathcal{A}}\biggl\{V\,\tilde c_t(a)+\sum_{j=0}^{K}Z_j(t)f_j(a)\biggr\}.
\end{equation}

For $V>0$, the objective in~\eqref{eq:dpprule} divided by $V$ charges edge $(k,m)$ the price $(Z_0(t)+Z_k(t))/V$, as in~\eqref{eq:effective-price}, and uses the next-slot idle cost $c(s',(0,0))$ in place of the continuation bias $h^{\boldsymbol{\lambda}}(s')$ of~\eqref{eq:bellman}. The policy thus credits immediate and delayed update benefits at prices that respond to budget usage, without an offline dual solve or a policy-mixture recovery step. With the slack $\sigma>0$ of Lemma~\ref{lem:slater-comm}, let $c_{\max}=\max_{s,a}c(s,a)$ and $B=\frac{1}{2}\bigl[(1+F_{\max}^2)+\sum_k(1+F_{\max,k}^2)\bigr]$.

\begin{theorem}\label{thm:dpp}
For $V\geq0$, lookahead DPP~\eqref{eq:dpprule} satisfies:
\begin{enumerate}
\item Every virtual queue is mean-rate stable, and every constraint in~\eqref{eq:freq} holds.
\item The time-average backlog satisfies
\begin{equation}
\limsup_{T\to\infty}\frac{1}{T}\sum_{t=1}^{T}\mathbb{E}\!\left[\sum_{j=0}^{K}Z_j(t)\right]
\leq\frac{B+2Vc_{\max}}{\sigma}.
\end{equation}
\end{enumerate}
\end{theorem}
 
\begin{proof}
The proof is given in Appendix~\ref{app:dpp}.
\end{proof}

Theorem~\ref{thm:dpp} establishes budget feasibility and an $O(V)$ backlog. A larger $V$ weights the CAE more heavily, and the queues grow until the prices $(Z_0(t)+Z_k(t))/V$ curb transmissions, so the budgets are met more slowly. The budget guarantee holds however the lookahead values an update, whereas the CAE attained depends on how well the one-step lookahead approximates the continuation bias $h^{\boldsymbol{\lambda}}$ in~\eqref{eq:bellman}. We next examine when one slot suffices.

\subsection{Horizon of the Lookahead Credit}\label{sec:horizon}

The lookahead~\eqref{eq:lookahead-cost} truncates the effect of an update after one slot. Its extension to $H\geq1$ idle slots is
\begin{equation}\label{eq:lookahead-H}
\tilde c_t^{(H)}(a)=c(S_t,a)+\sum_{h=1}^{H}\mathbb{E}\bigl[c\bigl(S_{t+h},(0,0)\bigr)\mid S_t,A_t=a\bigr],
\end{equation}
with $\tilde c_t^{(1)}=\tilde c_t$. As $0\leq\tilde c_t^{(H)}\leq(H+1)c_{\max}$, Theorem~\ref{thm:dpp} holds for policy~\eqref{eq:dpprule} with $\tilde c_t^{(H)}$ in place of $\tilde c_t$ and $(H+1)c_{\max}$ in place of $2c_{\max}$. The \emph{credit} $U^{H}_{k,m}=\tilde c_t^{(H)}((0,0))-\tilde c_t^{(H)}((k,m))$ of edge $(k,m)$ is the expected CAE saved over slots $t,\ldots,t+H$ by transmitting through $(k,m)$ instead of idling, and it depends on $S_t$ only through $S_t^m=(x,\hat x)$. After slot $t$, the idle slots in~\eqref{eq:lookahead-H} keep the estimate of source $m$ at some value $j$, and its expected cost per slot approaches
\begin{equation}\label{eq:long-run-cost}
g^m_j=\omega_m\sum_{x\in\mathcal{X}^m}\pi^m_x\,\delta^m(x,j),
\end{equation}
where $\boldsymbol{\pi}^m$ is the stationary source distribution. We call $g^m_j$ the \emph{long-run cost} of estimate $j$. The credit has a closed form for the following class of sources. The chain $\bm{Q}^m$ is \emph{symmetric} if $Q^m_{ii}=a_m$ and $Q^m_{ij}=(1-a_m)/(N_m-1)$ for $i\neq j$, which extends $\bm{Q}(a_m)$ of Section~\ref{sec:numerical} to $N_m$ states. Its mean holding time is $1/(1-a_m)$, and its \emph{persistence} $\theta_m=(N_ma_m-1)/(N_m-1)$ gives $[(\bm{Q}^m)^h]_{xx}=1/N_m+\theta_m^h(1-1/N_m)$, so $\theta_m^h$ measures how much of the current state the source retains after $h$ slots. Irreducibility and aperiodicity exclude $a_m=1$ and $(N_m,a_m)=(2,0)$, so $|\theta_m|<1$.

\begin{proposition}\label{prop:horizon}
If $\bm{Q}^m$ is symmetric, then
\begin{align}
U^{H}_{k,m}(x,\hat x)={}&\bigl(1-\theta_m^{H+1-d_k}\bigr)\,\bar U_{k,m}(x,\hat x) \notag\\
&+p_s^k\bigl(H-\Theta_H\bigr)\bigl(g^m_{\hat x}-g^m_x\bigr),\label{eq:horizon-credit}
\end{align}
where $\Theta_H=\sum_{h=1}^{H}\theta_m^h$ and $\bar U_{k,m}(x,\hat x)=p_s^k\omega_m\delta^m(x,\hat x)\bigl[1-d_k+\theta_m/(1-\theta_m)\bigr]$.
\end{proposition}

\begin{proof}
The proof is given in Appendix~\ref{app:dpp}.
\end{proof}

The first term in~\eqref{eq:horizon-credit} is the credit for correcting the current mismatch, and it settles geometrically in $H$. It lies within a fraction $\varepsilon\in(0,1)$ of its limit $\bar U_{k,m}$ if and only if $|\theta_m|^{H+1-d_k}\leq\varepsilon$, that is,
\begin{equation}\label{eq:horizon-needed}
H\geq\frac{\ln(1/\varepsilon)}{\ln(1/|\theta_m|)}-1+d_k.
\end{equation}
For a fast source with $|\theta_m|\leq\varepsilon$, a zero-delay update needs no lookahead and a delayed update needs one slot. For $\theta_m\in(0,1)$, $\ln(1/\theta_m)\geq1-\theta_m\geq1-a_m$, so $\ln(1/\varepsilon)$ mean holding times suffice, and the required horizon grows with the holding time. The second term compares the long-run costs of keeping $\hat x$ and $x$ as the estimate. It vanishes when $g^m_j$ is constant in $j$ and otherwise grows linearly in $H$, and then no finite horizon suffices. In addition,~\eqref{eq:lookahead-H} lets source $m$ idle after slot $t$, whereas its next successful update overwrites the estimate and ends the effect of the current one. The useful horizon is thus also limited by the time until source $m$ is served again, which depends on the budgets and the other sources and differs across sources.

The one-step lookahead uses $H=1$. When $g^m_j$ is constant in $j$,~\eqref{eq:horizon-credit} gives $U^{1}_{k,m}=(1-\theta_m^{2-d_k})\bar U_{k,m}$, which is close to $\bar U_{k,m}$ for fast sources but a vanishing fraction of it as the holding time grows. A persistent source under a tight budget waits long between updates, so its useful horizon is long, and the one-step lookahead undervalues it. For $\theta_m\in(0,1)$, $\delta^m(x,\hat x)>0$, and $k,k'\in\mathcal{K}_m$ with $d_k=0$, $d_{k'}=1$, and $p_s^k=p_s^{k'}$, the credit ratio $U^{H}_{k,m}/U^{H}_{k',m}=(1-\theta_m^{H+1})/(\theta_m-\theta_m^{H+1})$ equals $1+1/\theta_m$ at $H=1$, which is about $2$ for persistent sources, and tends to $1/\theta_m$ as $H\to\infty$, so the one-step lookahead also overvalues zero-delay sensors. If all sources have $g^m_j$ constant in $j$ and a common persistence $\theta$, and all sensors share a delay $d$, then $U^{H}_a=\zeta_HU^{1}_a$ for every action $a$, with $\zeta_H=(1-\theta^{H+1-d})/(1-\theta^{2-d})>0$. As $\tilde c_t^{(H)}(a)=\tilde c_t^{(H)}((0,0))-U^{H}_a$, policy~\eqref{eq:dpprule} with $\tilde c_t^{(H)}$ and $V$ then makes the same decisions as with $\tilde c_t$ and $\zeta_HV$. Hence the one-step lookahead suffices for fast sources and for homogeneous sources and sensors. When persistent sources with heterogeneous holding times compete for a limited budget, the typical case at scale, no single horizon fits all sources, and Section~\ref{sec:idx-dpp} uses the continuation value retained in the restricted-edge indices instead.

\subsection{Index-Priced DPP}\label{sec:idx-dpp}

Unlike a fixed horizon, the restricted Bellman equation behind the indices of Definition~\ref{def:whittle} accounts for the holding time of the source and for its later updates. We therefore replace the lookahead credit in~\eqref{eq:dpprule} by the indices and keep the virtual queues as prices. Let $W_{k,m}:\mathcal{S}^m\to\mathbb{R}$, $(k,m)\in\mathcal{E}$, be index tables, such as the finite indices of Definition~\ref{def:whittle} or their discounted counterparts, with $W_{(0,0)}=0$ and $W_{(k,m)}(S_t)=W_{k,m}(S_t^m)$. The \emph{index-priced DPP} policy chooses
\begin{equation}\label{eq:idx-dpp}
A_t^{\mathrm{I}}\in\arg\!\min_{a\in\mathcal{A}}\biggl\{-V\,W_a(S_t)+\sum_{j=0}^{K}Z_j(t)f_j(a)\biggr\}.
\end{equation}
For $V>0$, this is the index policy~\eqref{eq:wip-multi} with $\boldsymbol{\lambda}$ replaced by $\bm{z}_t/V$ and ties at zero resolved by idling, so it serves the edge whose index most exceeds its queue price $(Z_0(t)+Z_k(t))/V$ and idles if no index exceeds its price. The proof of Theorem~\ref{thm:dpp} uses the CAE term $V\tilde c_t(a)$ of~\eqref{eq:dpprule} only through its range, which becomes $V\bar W$ for~\eqref{eq:idx-dpp}, with $\bar W=\max_{a,s}W_a(s)-\min_{a,s}W_a(s)$.

\begin{corollary}\label{cor:idx-dpp}
If $\bar W<\infty$, then parts~1) and~2) of Theorem~\ref{thm:dpp} hold for~\eqref{eq:idx-dpp} with $2c_{\max}$ replaced by $\bar W$.
\end{corollary}

\begin{proof}
The proof is given in Appendix~\ref{app:dpp}.
\end{proof}

The guarantee holds for any bounded index table and requires no indexability. The $\gamma$-discounted counterpart of~\eqref{eq:whittle-def}, used in Section~\ref{sec:num-large}, satisfies $|W_{k,m}|\leq\omega_m\max_{x,\hat x}\delta^m(x,\hat x)/(1-\gamma)$ for every $\gamma<1$, as the discounted CAE of the restricted problem lies between $0$ and this value. The policy needs $|\mathcal{E}|$ index tables, each from a binary-action problem on $N_m^2$ states, and decides in $O(|\mathcal{E}|)$ time per slot.

\subsection{Online Learning with Unknown Link Reliabilities}\label{sec:ucb-dpp}

The queue updates use only observed transmissions, whereas the lookahead CAE requires link reliabilities, which we estimate from ACKs. Let $N_k(t)$ be the number of activations of sensor $k$ before slot $t$, $\hat p_s^k(t)$ their empirical success rate, $\tilde p_s^k(t)=\min\{1,\hat p_s^k(t)+u_k(t)\}$ the UCB estimate with $u_k(t)=\sqrt{\alpha\log t/(N_k(t)\vee 1)}$ and $\alpha>0$, and
\begin{equation}\label{eq:ucb-est}
\hat c_t^{\mathrm{UCB}}(k,m) = \tilde c_t(k,m)\bigr|_{p_s^k=\tilde p_s^k(t)},
\end{equation}
with $\hat c_t^{\mathrm{UCB}}(0,0)=\tilde c_t(0,0)$, where~\eqref{eq:lookahead-cost} uses the known kernels $\bm{Q}^m$. The UCB-DPP policy replaces $\tilde c_t$ with $\hat c_t^{\mathrm{UCB}}$ in~\eqref{eq:dpprule}. Let $\Psi_t(a)=V\tilde c_t(a)+\sum_jZ_j(t)f_j(a)$ be the true DPP objective, $k(a)$ the sensor of action $a$, with $k((0,0))=0$ and $u_0(t)=0$, and $k(t)=k(A_t^{\mathrm{UCB}})$ for the UCB-DPP action $A_t^{\mathrm{UCB}}$.

\begin{theorem}\label{thm:ucb-dpp}
Assume $\{p_s^k\}$ are the only unknown parameters and $\alpha\geq2$. For every $V\geq0$, the UCB-DPP policy satisfies:
\begin{enumerate}
\item (Feasibility and backlog) Parts~1) and~2) of Theorem~\ref{thm:dpp} hold.
\item (Confidence error) For every $t$ with $\min_kN_k(t)\geq1$, with probability at least $1-2Kt^{1-2\alpha}$,
\begin{equation}\label{eq:ucb-regret}
\Psi_t(A_t^{\mathrm{UCB}})\leq \Psi_t(a)+4Vc_{\max}\bigl(u_{k(t)}(t)+u_{k(a)}(t)\bigr)
\end{equation}
for every $a\in\mathcal{A}$. For every $T\geq K{+}1$,
\begin{equation}\label{eq:ucb-avg}
\frac{1}{T}\sum_{t=1}^{T}u_{k(t)}(t)\leq 2\sqrt{\frac{\alpha K\log T}{T}}+O\!\Bigl(\frac{K\sqrt{\log T}}{T}\Bigr).
\end{equation}
\end{enumerate}
\end{theorem}

\begin{proof}
The proof is given in Appendix~\ref{app:dpp}.
\end{proof}

Theorem~\ref{thm:ucb-dpp} preserves budget feasibility and the backlog bound while bounding the perturbation of the scheduling objective. By~\eqref{eq:ucb-avg}, the confidence width on the selected sensors vanishes on average. Algorithm~\ref{alg:ucb-dpp} combines reliability estimates, exploration, and queue updates in one procedure.

\begin{algorithm}[t]
\caption{UCB-DPP scheduling}\label{alg:ucb-dpp}
\begin{algorithmic}[1]
\Require Known model data, transmission budgets, $V$, $\alpha\geq2$.
\State $\bm{z}_1\gets\bm{0}$ and $N_k(1),\hat p_s^k(1)\gets0$, $k\in\mathcal{K}$.
\For{$t=1,2,\ldots$}
  \State Observe $S_t$.
  \If{$\min_kN_k(t)=0$}
    \State Choose an untried sensor $k$ and $m\in\mathcal{M}_k$.
    \State $A_t^{\mathrm{UCB}}\gets(k,m)$.
  \Else
    \State Compute $\hat c_t^{\mathrm{UCB}}(a)$ via~\eqref{eq:ucb-est}, $a\in\mathcal{A}$.
    \State Select $A_t^{\mathrm{UCB}}$ by~\eqref{eq:dpprule} with cost $\hat c_t^{\mathrm{UCB}}$.
  \EndIf
  \State Execute $A_t^{\mathrm{UCB}}$ and observe ACK/NACK.
  \State Update $N_k,\hat p_s^k$, destination estimates, and queues.
\EndFor
\end{algorithmic}
\end{algorithm}

\section{Numerical Evaluation}\label{sec:numerical}

Let $\bm{Q}(a)$ be the three-state transition matrix with diagonal $a$ and off-diagonal entries $(1-a)/2$, and define the CAE matrices
\begin{equation}\label{eq:delta-main}
\bm{C}_{\mathrm{main}}=
\begin{bmatrix}
0 & 10 & 20\\
20 & 0 & 10\\
30 & 20 & 0
\end{bmatrix},\quad
\bm{C}_{\mathrm{cyc}}=
\begin{bmatrix}
0 & 10 & 30\\
30 & 0 & 10\\
10 & 30 & 0
\end{bmatrix}.
\end{equation}
In this section, a sensor $(p,d)$ denotes a sensor with success probability $p$ and delivery delay $d$. The main instance $\mathrm{I}_{\mathrm{main}}$ has $M=3$ sources and $K=2$ sensors. Sensor~1 is $(0.9,1)$ and covers all sources, and sensor~2 is $(0.55,0)$ and covers sources~2 and~3. Sources~1--3 follow $\bm{Q}(0.9)$, $\bm{Q}(0.2)$, and $\bm{Q}(0.8)$, sources~1 and~2 use $\bm{C}_{\mathrm{main}}$, source~3 has uniform mismatch cost $15$, and $(F_{\max},F_{\max,1},F_{\max,2})=(0.5,0.35,0.30)$. The binary source is symmetric with self-transition probability $\beta$ and unit mismatch cost. All small instances use $\omega_m=1$.

\begin{figure}[htp]
\centering
\begin{minipage}[t]{0.24\textwidth}
\centering
\includegraphics[width=\linewidth]{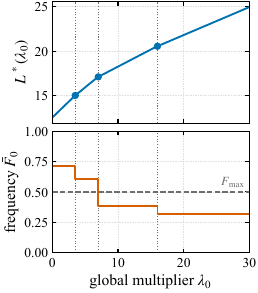}
\caption{Inner optimal value and global transmission frequency versus $\lambda_0$.}
\label{fig:pwlc}
\end{minipage}
\hfill
\begin{minipage}[t]{0.24\textwidth}
\centering
\includegraphics[width=\linewidth]{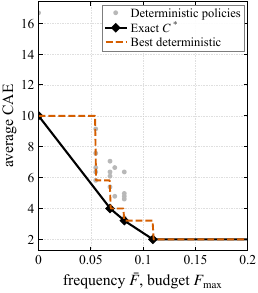}
\caption{Deterministic policies and the exact optimum versus the budget.}
\label{fig:mixture}
\end{minipage}
\end{figure}

\subsection{Small Instances}\label{sec:num-index}\label{sec:num-overlap}

Fig.~\ref{fig:pwlc} varies the global multiplier on $\mathrm{I}_{\mathrm{main}}$ with the sensor multipliers at zero. The inner value is PWLC with slope equal to the global transmission frequency, which falls in steps as $\lambda_0$ rises, and at each breakpoint the frequency jumps between the two active policies (Theorem~\ref{thm:pwlc-vector}). The budget $F_{\max}$ lies between two frequency plateaus, so no inner-optimal deterministic policy uses it exactly. Fig.~\ref{fig:mixture} serves source~1 of $\mathrm{I}_{\mathrm{main}}$ by sensor~1 alone, which leaves a single budget. Each gray point is a deterministic policy on one of its recurrent classes. The exact optimum, computed from~\eqref{eq:occupation-lp}, is the lower convex envelope of these points and mixes the two policies at the ends of each segment (Theorem~\ref{thm:mixture}). The best single deterministic policy lies on a staircase above it, so without mixing part of the budget stays unused. On $\mathrm{I}_{\mathrm{main}}$, DSG with $N=200$ inner solves gives a dual bound close to $C^*$ (Proposition~\ref{prop:dsg}).

\begin{figure}[htp]
\centering
\begin{minipage}[t]{0.24\textwidth}
\centering
\includegraphics[width=\linewidth]{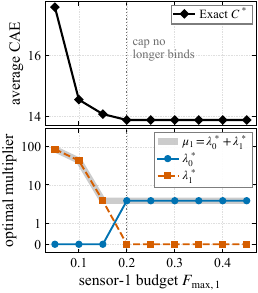}
\caption{CAE and multipliers versus the sensor-1 budget.}
\label{fig:caps}
\end{minipage}
\hfill
\begin{minipage}[t]{0.24\textwidth}
\centering
\includegraphics[width=\linewidth]{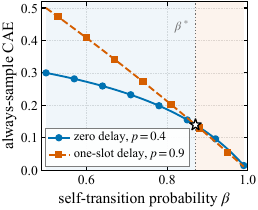}
\caption{Always-sample CAE versus persistence. Shading marks the better sensor.}
\label{fig:delay-rel}
\end{minipage}
\end{figure}

Fig.~\ref{fig:caps} relaxes the budget of sensor~1 on $\mathrm{I}_{\mathrm{main}}$. The CAE decreases and saturates once the other budgets bind. Near saturation, the charge shifts from the sensor-1 multiplier to the global multiplier while their sum $\mu_1$ stays constant, as Proposition~\ref{prop:effective-price} predicts.

For the binary source, the always-sample CAE in Fig.~\ref{fig:delay-rel} favors a zero-delay sensor $(0.4,0)$ for a rapidly changing source and a delayed sensor $(0.9,1)$ for a persistent one, with the crossover predicted by Proposition~\ref{prop:delay-rel}.

\begin{figure}[htp]
\centering
\begin{minipage}[t]{0.24\textwidth}
\centering
\includegraphics[width=\linewidth]{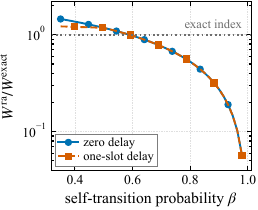}
\caption{Renewal-approximation index relative to the exact index.}
\label{fig:idx-accuracy}
\end{minipage}
\hfill
\begin{minipage}[t]{0.24\textwidth}
\centering
\includegraphics[width=\linewidth]{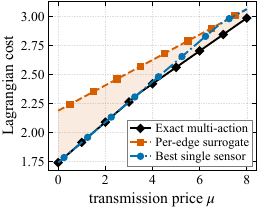}
\caption{Lagrangian cost versus the transmission price, persistent source.}
\label{fig:overlap-slow}
\end{minipage}
\end{figure}

For restricted projects with non-uniform CAE and $\gamma=0.999$, the discounted passive sets are nested across $121$ subsidies, as indexability requires.

Fig.~\ref{fig:idx-accuracy} compares the renewal-approximation index with the exact restricted-edge index for the binary source and a sensor $(0.7,0)$ or $(0.7,1)$. The approximation overvalues fast-source updates and increasingly undervalues persistent-source updates, whose continuation value it omits (Proposition~\ref{prop:source-gains}).

In Fig.~\ref{fig:overlap-slow}, sensors $(0.5,0)$ and $(0.9,1)$ cover one source with $\bm{C}_{\mathrm{cyc}}$ and $\bm{Q}(0.9)$. The per-edge index policy over-prioritizes the reliable delayed sensor, whereas for a fast source with $\bm{Q}(0.2)$ it matches the exact Lagrangian optimum. Each restricted edge assumes repeated use of one sensor and so misses the value of switching sensors as states evolve or transmissions fail.

\begin{figure}[htp]
\centering
\begin{minipage}[t]{0.24\textwidth}
\centering
\includegraphics[width=\linewidth]{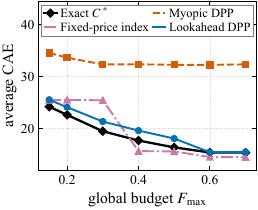}
\caption{CAE versus the global budget.}
\label{fig:policy-comp}
\end{minipage}
\hfill
\begin{minipage}[t]{0.24\textwidth}
\centering
\includegraphics[width=\linewidth]{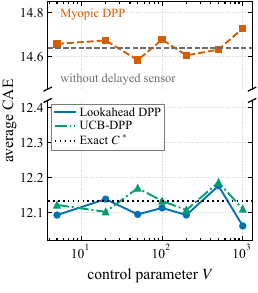}
\caption{CAE of the DPP policies versus $V$.}
\label{fig:dpp-cae}
\end{minipage}
\end{figure}

With $\bm{C}_{\mathrm{cyc}}$ in place of $\bm{C}_{\mathrm{main}}$, the optimal CAE in Fig.~\ref{fig:policy-comp} falls with the global budget until the sensor budgets bind, and lookahead DPP tracks this decrease. Myopic DPP, which replaces $\tilde c_t(a)$ by $c(S_t,a)$ in~\eqref{eq:dpprule}, never uses the delayed sensor. The fixed-price index policy~\eqref{eq:wip-multi} can exceed or underuse a budget.

In Fig.~\ref{fig:dpp-cae}, a delayed sensor $(0.9,1)$ covers sources~1 and~2, which follow $\bm{Q}(0.5)$ with $\bm{C}_{\mathrm{cyc}}$ and $\bm{Q}(0.9)$ with uniform cost $15$, a zero-delay sensor $(0.5,0)$ covers source~2, and $(F_{\max},F_{\max,1},F_{\max,2})=(0.6,0.4,0.3)$. For every $V$, myopic DPP performs as if the delayed sensor were absent, whereas lookahead DPP stays close to the exact optimum. \emph{Delayed updates must be credited for the future errors they prevent.} UCB-DPP, which learns the reliabilities, performs like lookahead DPP. The average backlog of both policies grows linearly in $V$, in line with Theorems~\ref{thm:dpp} and~\ref{thm:ucb-dpp}.

\subsection{Large-Scale Facility Monitoring}\label{sec:num-large}

Up to $M=1000$ zones and proportionally many sensors are placed randomly with overlapping coverage. Half the sensors are reliable, delayed, and tightly budgeted, and half are lossy and zero-delay. Each zone has a random weight, a chain $\bm{Q}(a)$ whose change rate scales with $M$ to keep updates budget-limited, and $\bm{C}_{\mathrm{main}}$, $\bm{C}_{\mathrm{cyc}}$, or a uniform cost, so $g^m_j$ varies with $j$ only in $\bm{C}_{\mathrm{main}}$ zones. The CAE is normalized by $\mathrm{LB}=\max_{\boldsymbol{\lambda}\geq\bm{0}}D_{\mathrm{rel}}(\boldsymbol{\lambda})\leq C^*$ from~\eqref{eq:relaxed-bound}, with $95\%$ confidence intervals over topologies. Myopic DPP is not run on the two largest networks.

\begin{figure}[htp]
\centering
\begin{minipage}[t]{0.24\textwidth}
\centering
\includegraphics[width=\linewidth]{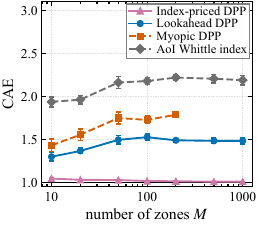}
\caption{CAE normalized by LB versus the number of zones.}
\label{fig:large-size}
\end{minipage}
\hfill
\begin{minipage}[t]{0.24\textwidth}
\centering
\includegraphics[width=\linewidth]{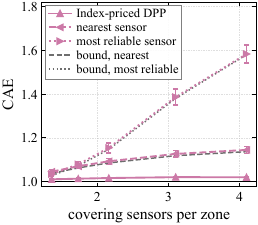}
\caption{CAE normalized by LB versus coverage overlap, $M=100$.}
\label{fig:large-overlap}
\end{minipage}
\end{figure}

In Fig.~\ref{fig:large-size}, index-priced DPP stays close to LB at every size, whereas the same index policy with fixed relaxation prices exceeds the budgets. The AoI Whittle index of~\cite{Kadota2018AoIScheduling}, evaluated at the current age of each source and priced by the same virtual queues, does worse on every topology. Lookahead DPP stays well above LB for every $V$, and the data confirm each mechanism of Proposition~\ref{prop:horizon}. It is near-optimal at every horizon in small networks of fast zones with constant $g^m_j$. It favors fast zones, and equal change rates remove most of its gap. It routes most updates through zero-delay sensors, and removing delays narrows its gap. With equal change rates and delays, it matches index-priced DPP. Longer horizons bring it gradually to index-priced DPP unless varying $g^m_j$ makes its gap grow again.

In Fig.~\ref{fig:large-overlap}, index-priced DPP stays near LB as coverage grows, whereas its variants that serve each zone only through its nearest or its most reliable covering sensor fall increasingly behind and stay near their own bounds. As LB retains all sensor choices, the future choices omitted by per-edge indices (Fig.~\ref{fig:overlap-slow}) cost little at scale.

\section{Conclusion}\label{sec:conclusion}

We studied semantic-aware status-update scheduling with heterogeneous sensors and overlapping coverage under global and per-sensor transmission budgets. Sensor selection must account for source dynamics and the future value of an update: a lossier zero-delay sensor can outperform a more reliable delayed sensor when the source changes rapidly. Evaluating edges as independent projects misses the value of future sensor choices for an isolated persistent source, whereas this omission costs little in large networks. Virtual queues guarantee the long-run budgets under lookahead DPP, its extension that learns link reliabilities, and index-priced DPP. The closed form of the lookahead credit predicts, and the simulations confirm, that a one-step lookahead suffices when all sources change rapidly, or when all sources change at the same rate and all sensors have the same delivery delay. When updates are budget-limited and sources change at different rates, the typical case at scale, restricted-edge indices supply the continuation value, and index-priced DPP attains a CAE close to the source-decomposition lower bound. Future work will seek CAE optimality guarantees for scalable online policies, learn restricted-edge indices from ACKs, and extend the framework to partial observations and decentralized decisions.

\appendices

\section{Proofs for Section~\ref{sec:exact}}\label{app:exact}

\begin{IEEEproof}[Proof of Lemma~\ref{lem:slater-comm}]
Under $\pi^{\mathrm{SA}}$, the actions $A_t$ are i.i.d.\ and independent of the sources and ACKs, with $\pi^{\mathrm{SA}}(k,m)=\epsilon/M_k$ for $(k,m)\in\mathcal{E}$ and $\pi^{\mathrm{SA}}(0,0)=1-K\epsilon>0$, since $\epsilon<F_{\max}/K\leq1/K$. Hence $\bar F_0(\pi^{\mathrm{SA}})=K\epsilon$ and $\bar F_k(\pi^{\mathrm{SA}})=\epsilon$ for every initial state, and~\eqref{eq:slater-margin} gives~\eqref{eq:strict-feasibility}.

Each $\bm{Q}^m$ is irreducible and aperiodic, hence primitive: there is $n_0\geq1$ with $(\bm{Q}^m)^{n}>0$ entrywise for all $n\geq n_0$ and $m\in\mathcal{M}$. Fix $s=(x^m,\hat x^m)_m$, $s'=(y^m,\hat y^m)_m$, $n\geq2n_0+M-1$, $k_m\in\mathcal{K}_m$, and $\tau_m=n_0+m$. Let $\mathcal{V}$ be the event that, for all $m$, $A_{\tau_m}=(k_m,m)$, $H^{k_m}_{\tau_m}=1$, $X^m_{\tau_m}=\hat y^m$, $X^m_{n+1}=y^m$, and $A_t=(0,0)$ for the other $t\leq n$. On $\mathcal{V}$, \eqref{eq:recon-next} gives $S_{n+1}=s'$. With $\bm{P}_{\mathrm{SA}}$ the transition matrix of $\{S_t\}$ under $\pi^{\mathrm{SA}}$,
\begin{align}
[\bm{P}_{\mathrm{SA}}^{n}]_{s,s'}
&\geq\mathbb{P}(\mathcal{V}\mid S_1=s)
\stackrel{(a)}{=}(1-K\epsilon)^{n-M}\prod_{m}\frac{\epsilon\,p_s^{k_m}}{M_{k_m}} \notag\\
&\quad\times\prod_{m}(\bm{Q}^m)^{\tau_m-1}_{x^m,\hat y^m}(\bm{Q}^m)^{n+1-\tau_m}_{\hat y^m,y^m}
\stackrel{(b)}{>}0,
\end{align}
where (a) uses the action law and the independence of the actions, the ACKs, and the $M$ sources, and (b) uses $\epsilon>0$, $1-K\epsilon>0$, $p_s^k>0$, and $\tau_m-1,\,n+1-\tau_m\geq n_0$. Thus $\bm{P}_{\mathrm{SA}}^{n}>0$ entrywise for every $n\geq2n_0+M-1$, so $\bm{P}_{\mathrm{SA}}$ is irreducible, its period divides both $n$ and $n+1$ and equals $1$, and the MDP is communicating~\cite[Sec.~8.3]{Puterman1994}.
\end{IEEEproof}

\begin{IEEEproof}[Proof of Theorem~\ref{thm:bellman}]
Fix $\boldsymbol{\lambda}\geq0$ and let $\mathbb{E}_s^{\pi}[\cdot]=\mathbb{E}^{\pi}[\cdot\mid S_1=s]$. The cost~\eqref{eq:lagcost} is bounded on the finite set $\mathcal{S}\times\mathcal{A}$, and the MDP is communicating by Lemma~\ref{lem:slater-comm}, hence weakly communicating. Its optimal gain $L^*(\boldsymbol{\lambda})$ is therefore independent of $s$~\cite[Sec.~8.3]{Puterman1994}, and the multichain optimality equations of~\cite[Ch.~9]{Puterman1994} have a solution $(L^*(\boldsymbol{\lambda})\bm{1},\bm{h}^{\boldsymbol{\lambda}})$. For a constant gain, the first holds for every action and the second is~\eqref{eq:bellman}. Let $\pi^*_{\boldsymbol{\lambda}}\in\mathcal{P}_{\mathrm{MD}}$ attain the minimum in~\eqref{eq:bellman} at every $s$. For all $\pi\in\mathcal{P}$, $s$, and $T$,
\begin{equation}
\sum_{t=1}^{T}\mathbb{E}_s^{\pi}[\ell^{\boldsymbol{\lambda}}(S_t,A_t)]-TL^*(\boldsymbol{\lambda})\stackrel{(a)}{\geq}-2\|\bm{h}^{\boldsymbol{\lambda}}\|_\infty,
\end{equation}
where (a) telescopes~\eqref{eq:bellman} at $(S_t,A_t)$ using $\mathbb{E}_s^{\pi}[h^{\boldsymbol{\lambda}}(S_{t+1})\mid\mathsf{I}_t,A_t]=\sum_{s'}P(s'\mid S_t,A_t)h^{\boldsymbol{\lambda}}(s')$, with $|\cdot|\leq2\|\bm{h}^{\boldsymbol{\lambda}}\|_\infty$ for $\pi=\pi^*_{\boldsymbol{\lambda}}$. Dividing by $T$ and letting $T\to\infty$ gives $\bar L_s^{\boldsymbol{\lambda}}(\pi^*_{\boldsymbol{\lambda}})=L^*(\boldsymbol{\lambda})\leq\bar L_s^{\boldsymbol{\lambda}}(\pi)$ for every $s$.
\end{IEEEproof}

\begin{IEEEproof}[Proof of Theorem~\ref{thm:pwlc-vector}]
Throughout, $\pi$ ranges over $\mathcal{P}_{\mathrm{MD}}$. Let $\bm{F}_{\max}=(F_{\max,j})_{j=0}^{K}$ and $\Phi_{\pi,s}(\boldsymbol{\lambda})=\bar C_s(\pi)+\langle\boldsymbol{\lambda},\bar{\bm{F}}_s(\pi)\rangle$ for $\boldsymbol{\lambda}\in\mathbb{R}^{K+1}$. We first show that the Lagrangian average of each $\pi$ is the affine function $\Phi_{\pi,s}$. For a stage function $g$, let $\bm{P}_\pi=[P(s'\mid s,\pi(s))]_{s,s'}$ and $\bm{g}_\pi=(g(s,\pi(s)))_{s}$, so $\mathbb{E}^{\pi}[g(S_t,A_t)\mid S_1=s]=[\bm{P}_\pi^{t-1}\bm{g}_\pi](s)$ by~\eqref{eq:kernel}. The Ces\`aro limit $\bar{\bm{P}}_\pi=\lim_{T}T^{-1}\sum_{t=1}^{T}\bm{P}_\pi^{t-1}$ exists, is stochastic, and satisfies $\bar{\bm{P}}_\pi\bm{P}_\pi=\bar{\bm{P}}_\pi$~\cite[App.~A]{Puterman1994}, so the long-run average of $g$ from $s$ is $[\bar{\bm{P}}_\pi\bm{g}_\pi](s)$. This average is linear in $g$, and $\ell^{\boldsymbol{\lambda}}=c+\sum_j\lambda_jf_j$ by~\eqref{eq:lagcost}, so every $\boldsymbol{\lambda}\geq0$ satisfies
\begin{equation}\label{eq:lag-affine}
\bar L_s^{\boldsymbol{\lambda}}(\pi)=\bar C_s(\pi)+\sum_{j=0}^{K}\lambda_j\bar F_{j,s}(\pi)=\Phi_{\pi,s}(\boldsymbol{\lambda}).
\end{equation}

Next, a Bellman-optimal policy attains $L^*(\boldsymbol{\lambda})$ from every initial state. Fix $\boldsymbol{\lambda}\geq0$ and let $\pi^*$ attain the minimum in~\eqref{eq:bellman} at every $s$. In vector form,~\eqref{eq:bellman} at $\pi^*$ reads $L^*(\boldsymbol{\lambda})\bm{1}=\bm{\ell}^{\boldsymbol{\lambda}}_{\pi^*}+\bm{P}_{\pi^*}\bm{h}^{\boldsymbol{\lambda}}-\bm{h}^{\boldsymbol{\lambda}}$. Multiplying it by $\bar{\bm{P}}_{\pi^*}$, which satisfies $\bar{\bm{P}}_{\pi^*}\bm{1}=\bm{1}$ and $\bar{\bm{P}}_{\pi^*}\bm{P}_{\pi^*}=\bar{\bm{P}}_{\pi^*}$, cancels the bias terms and gives
\begin{equation}
L^*(\boldsymbol{\lambda})\bm{1}=\bar{\bm{P}}_{\pi^*}\bm{\ell}^{\boldsymbol{\lambda}}_{\pi^*},
\end{equation}
so $\Phi_{\pi^*,s}(\boldsymbol{\lambda})=L^*(\boldsymbol{\lambda})$ for every $s$ by~\eqref{eq:lag-affine}. Since $L^*(\boldsymbol{\lambda})$ is the infimum of $\bar L_s^{\boldsymbol{\lambda}}$ over $\mathcal{P}\supseteq\mathcal{P}_{\mathrm{MD}}$ and does not depend on $s$ by Theorem~\ref{thm:bellman},~\eqref{eq:lag-affine} also gives, for every $s$,
\begin{equation}
L^*(\boldsymbol{\lambda})\leq\min_{\pi}\Phi_{\pi,s}(\boldsymbol{\lambda})\leq\Phi_{\pi^*,s}(\boldsymbol{\lambda})=L^*(\boldsymbol{\lambda}).
\end{equation}
Equality therefore holds throughout, which is~\eqref{eq:pwlc-envelope}.

The R.H.S. of~\eqref{eq:pwlc-envelope} defines $\hat L_s=\min_{\pi}\Phi_{\pi,s}$ on all of $\mathbb{R}^{K+1}$, and $\hat L_s=L^*$ on $\mathbb{R}_+^{K+1}$. As a finite minimum of affine functions with gradients $\bar{\bm{F}}_s(\pi)\geq0$, $\hat L_s$ is concave and nondecreasing in every $\lambda_j$. It equals $\Phi_{\pi,s}$ on the closed polyhedron $\mathcal{C}_{\pi,s}=\{\boldsymbol{\lambda}:\Phi_{\pi,s}(\boldsymbol{\lambda})\leq\Phi_{\pi',s}(\boldsymbol{\lambda}),\,\forall\pi'\}$, and $\bigcup_{\pi}\mathcal{C}_{\pi,s}=\mathbb{R}^{K+1}$, so $L^*$ is PWLC. By~\eqref{eq:dual-objective}, $D=\min_{\pi}\{\Phi_{\pi,s}-\langle\cdot,\bm{F}_{\max}\rangle\}$ on $\mathbb{R}_+^{K+1}$ with the same pieces, so $D$ is PWLC as well.

It remains to identify the superdifferential. A vector $\bm g$ is a supergradient of $\hat L_s$ at $\boldsymbol{\lambda}$ if and only if $-\bm g$ is a subgradient of the convex function $-\hat L_s=\max_{\pi}(-\Phi_{\pi,s})$. By Danskin's theorem~\cite[Thm.~D.4.4.2]{HiriartUrruty2001Fundamentals}, the subdifferential of this maximum of affine functions is the convex hull of the gradients of its active pieces, so every $\boldsymbol{\lambda}\in\mathbb{R}^{K+1}$ satisfies
\begin{equation}
\partial\hat L_s(\boldsymbol{\lambda})=\operatorname{conv}\{\bar{\bm{F}}_s(\pi):\pi\text{ active at }\boldsymbol{\lambda}\},
\end{equation}
which is~\eqref{eq:superdiff}. That each $\bar{\bm{F}}_s(\pi)$ with $\pi$ active is a supergradient, which is all that DSG uses, also follows directly from $\hat L_s(\boldsymbol\lambda')\leq\Phi_{\pi,s}(\boldsymbol\lambda')=\hat L_s(\boldsymbol\lambda)+\langle\bar{\bm F}_s(\pi),\boldsymbol\lambda'-\boldsymbol\lambda\rangle$.
\end{IEEEproof}

\begin{IEEEproof}[Proof of Theorem~\ref{thm:mixture}]
Write $\mathbb{P}_s^{\pi}=\mathbb{P}^{\pi}(\cdot\mid S_1=s)$, $\mathbb{E}_s^{\pi}$ likewise, and $\langle g,\bm{x}\rangle=\sum_{y,a}g(y,a)x(y,a)$ for a stage function $g$. We compare~\eqref{eq:CMDP} with the occupation-measure LP
\begin{align}
\mathcal{O}=\Bigl\{&\bm{x}\in\mathcal{D}(\mathcal{S}\times\mathcal{A}): \notag\\
&\sum_a x(s',a)=\sum_{y,a}x(y,a)P(s'\mid y,a),\ \forall s'\Bigr\},\label{eq:occupation-polytope}
\end{align}
\begin{align}
C^{\mathrm{LP}}=\min_{\bm{x}\in\mathcal{O}}\ &\langle c,\bm{x}\rangle \notag\\
\text{s.t.}\ &\langle f_j,\bm{x}\rangle\leq F_{\max,j},\quad 0\leq j\leq K,\label{eq:occupation-lp}
\end{align}
with feasible set $\mathcal{O}_{\mathrm{feas}}$. We show that $C^{\mathrm{LP}}$ bounds every $C_s^*$ from below, that an optimal vertex of~\eqref{eq:occupation-lp} splits into at most $K+1$ deterministic policies on recurrent classes, and that mixing these policies attains $C^{\mathrm{LP}}$ from every initial state.

For the lower bound, fix $s$ and $\pi\in\mathcal{P}$ satisfying~\eqref{eq:freq}, and let $x_T(y,a)=T^{-1}\sum_{t=1}^{T}\mathbb{P}_s^{\pi}(S_t=y,A_t=a)$. Although $\pi$ may depend on the whole history, the next state does not. Given $\mathsf{I}_t$ and $A_t$, the state $S_{t+1}$ has law $P(\cdot\mid S_t,A_t)$ by~\eqref{eq:kernel}, since $H_t$ is independent of the past. Taking expectations gives $\mathbb{P}_s^{\pi}(S_{t+1}=s')=\sum_{y,a}\mathbb{P}_s^{\pi}(S_t=y,A_t=a)P(s'\mid y,a)$, and summing over $t\leq T$ yields
\begin{align}
&\sum_a x_T(s',a)-\sum_{y,a}x_T(y,a)P(s'\mid y,a) \notag\\
&\quad=\frac{\mathbb{I}\{s'=s\}-\mathbb{P}_s^{\pi}(S_{T+1}=s')}{T}\in\Bigl[-\frac1T,\frac1T\Bigr].\label{eq:occ-balance}
\end{align}
Every limit point $\bar{\bm{x}}$ of $\{\bm{x}_T\}$ therefore lies in $\mathcal{O}$. Since $\langle g,\bm{x}_T\rangle=T^{-1}\sum_{t=1}^{T}\mathbb{E}_s^{\pi}[g(S_t,A_t)]$, the value $\langle g,\bar{\bm{x}}\rangle$ is a subsequential limit of these averages and is at most their $\limsup$. With $g=c$ and $g=f_j$ and by~\eqref{eq:freq},
\begin{equation}
\langle c,\bar{\bm{x}}\rangle\leq\bar C_s(\pi),\qquad
\langle f_j,\bar{\bm{x}}\rangle\leq\bar F_{j,s}(\pi)\leq F_{\max,j}.
\end{equation}
Hence $\bar{\bm{x}}\in\mathcal{O}_{\mathrm{feas}}$ and $C^{\mathrm{LP}}\leq\bar C_s(\pi)$, so $C^{\mathrm{LP}}\leq C_s^*$ for every $s$.

Next, we split an optimal vertex. By Lemma~\ref{lem:slater-comm}, the stationary occupation measure of $\pi^{\mathrm{SA}}$ lies in the polytope $\mathcal{O}_{\mathrm{feas}}$, so~\eqref{eq:occupation-lp} has an optimal vertex $\bm{x}^*$. Let $\mathcal{J}=\{j:\langle f_j,\bm{x}^*\rangle=F_{\max,j}\}$ collect the binding budgets, $r=\operatorname{rank}\{f_j\}_{j\in\mathcal{J}}$, and $\mathcal{F}$ the minimal face of $\mathcal{O}$ containing $\bm{x}^*$, so $\bm{x}^*\in\operatorname{ri}\mathcal{F}$~\cite[Thm.~18.2]{Rockafellar1970Convex}. Suppose that $\dim\mathcal{F}>r$. The conditions $\langle f_j,\bm{v}\rangle=0$, $j\in\mathcal{J}$, are at most $r$ independent linear conditions, so some nonzero $\bm{v}\in\operatorname{span}(\mathcal{F}-\bm{x}^*)$ satisfies all of them. For small $\theta>0$, the points $\bm{x}^*\pm\theta\bm{v}$ lie in $\mathcal{F}\subseteq\mathcal{O}$ because $\bm{x}^*\in\operatorname{ri}\mathcal{F}$. They meet every binding budget with equality because $\langle f_j,\bm{v}\rangle=0$ for $j\in\mathcal{J}$, and every other budget because it holds strictly at $\bm{x}^*$. Both points therefore lie in $\mathcal{O}_{\mathrm{feas}}$ and have midpoint $\bm{x}^*$, which contradicts that $\bm{x}^*$ is a vertex. Hence $\dim\mathcal{F}\leq r$, and Carath\'eodory's theorem~\cite[Thm.~17.1]{Rockafellar1970Convex} in $\operatorname{aff}\mathcal{F}$ gives $\bm{x}^*=\sum_{i=0}^{r}q_i\bm{x}^i$ with $q_i\geq0$, $\sum_iq_i=1$, and $\bm{x}^i\in\operatorname{vert}\mathcal{F}\subseteq\operatorname{vert}\mathcal{O}$. By~\eqref{eq:f0-sum}, $r\leq K$, and we set $q_i=0$ and $\bm{x}^i=\bm{x}^0$ for $r<i\leq K$. Every vertex of $\mathcal{O}$ is the stationary state--action law of a deterministic policy on one of its recurrent classes~\cite{HordijkKallenberg1984,Altman1999CMDP}, that is, $x^i(y,a)=\varrho_i(y)\mathbb{I}\{a=\pi_i^*(y)\}$, where $\pi_i^*\in\mathcal{P}_{\mathrm{MD}}$ and $\varrho_i$ is its stationary law on a recurrent class $\mathcal{R}_i$, zero outside. Then $\langle c,\bm{x}^i\rangle=\bar C(\pi_i^*;\mathcal{R}_i)$ and $\langle f_j,\bm{x}^i\rangle=\bar F_j(\pi_i^*;\mathcal{R}_i)$, and the optimality and feasibility of $\bm{x}^*$ give~\eqref{eq:mixture} with $C^{\mathrm{LP}}$ in place of $C^*$.

We now show that mixing these policies attains $C^{\mathrm{LP}}$ from every initial state. Let $\vartheta_i=\min\{t:S_t\in\mathcal{R}_i\}$, let $\pi^{(i)}$ follow $\pi^{\mathrm{SA}}$ for $t<\vartheta_i$ and $\pi_i^*$ afterwards, and let $\tilde\pi$ draw $\iota$ with $\mathbb{P}(\iota=i)=q_i$ at $t=1$, independently of $S_1$, and follow $\pi^{(\iota)}$. Write $\mathbb{E}_s^{(i)}=\mathbb{E}_s^{\pi^{(i)}}$. The initial phase under $\pi^{\mathrm{SA}}$ has finite expected length, since $\pi^{(i)}$ acts as the irreducible $\pi^{\mathrm{SA}}$ before $\vartheta_i$ and hence $\mathbb{E}_s^{(i)}[\vartheta_i]\leq\bar\vartheta=\max_{i',y}\mathbb{E}_y^{\pi^{\mathrm{SA}}}[\vartheta_{i'}]<\infty$~\cite[App.~A]{Puterman1994}. From $\vartheta_i$ on, $S_t\in\mathcal{R}_i$ and $A_t=\pi_i^*(S_t)$, as $\mathcal{R}_i$ is closed under $\pi_i^*$. To see that the initial phase does not affect the averages, fix $g$, let $\bar g_i=\langle g,\bm{x}^i\rangle$, and let $w_i$ solve the Poisson equation $w_i=g(\cdot,\pi_i^*(\cdot))-\bar g_i+\bm{P}_iw_i$, where $\bm{P}_i$ is the transition matrix of $\pi_i^*$ on $\mathcal{R}_i$~\cite[Sec.~8.2]{Puterman1994}. By~\eqref{eq:kernel}, $\mathbb{E}_s^{(i)}[w_i(S_{t+1})\mid\mathsf{I}_t]=w_i(S_t)-g(S_t,A_t)+\bar g_i$ on $\{\vartheta_i\leq t\}\in\sigma(\mathsf{I}_t)$, so the terms with $\vartheta_i\leq t\leq T$ telescope to $w_i(S_{\vartheta_i})-w_i(S_{T+1})$. As $\mathbb{P}_s^{\tilde\pi}=\sum_iq_i\mathbb{P}_s^{\pi^{(i)}}$ and $\bm{x}^*=\sum_iq_i\bm{x}^i$,
\begin{align}
&\Bigl|\sum_{t=1}^{T}\mathbb{E}_s^{\tilde\pi}[g(S_t,A_t)]-T\langle g,\bm{x}^*\rangle\Bigr| \notag\\
&\leq\sum_iq_i\Bigl|\mathbb{E}_s^{(i)}\Bigl[\sum_{t<\vartheta_i,\,t\leq T}\bigl(g(S_t,A_t)-\bar g_i\bigr) \notag\\
&\quad+\bigl(w_i(S_{\vartheta_i})-w_i(S_{T+1})\bigr)\mathbb{I}\{\vartheta_i\leq T\}\Bigr]\Bigr| \notag\\
&\leq2\|g\|_\infty\bar\vartheta+2\max_i\|w_i\|_\infty,
\end{align}
where the last bound uses $\mathbb{E}_s^{(i)}[\vartheta_i]\leq\bar\vartheta$. Dividing by $T$ and letting $T\to\infty$ with $g=c,f_j$ gives $\bar C_s(\tilde\pi)=C^{\mathrm{LP}}$ and $\bar F_{j,s}(\tilde\pi)=\langle f_j,\bm{x}^*\rangle\leq F_{\max,j}$ from every $s$.

It remains to show that $C^{\mathrm{LP}}$ is attained within $\mathcal{P}$. The policy $\tilde\pi$ uses $\iota$, which is not part of $\mathsf{I}_t$, so we pass to a Markov policy with the same state--action marginals. Fix $s$. The identity behind~\eqref{eq:occ-balance} holds under each $\pi^{(i)}$, hence under $\tilde\pi$, so the Markov policy $\pi'_t(a\mid y)=\mathbb{P}_s^{\tilde\pi}(A_t=a\mid S_t=y)$ has the marginals $\mathbb{P}_s^{\tilde\pi}(S_t=y,A_t=a)$~\cite[Thm.~5.5.1]{Puterman1994}. The averages in~\eqref{eq:CMDP} depend only on these marginals, so $\pi'\in\mathcal{P}$ satisfies~\eqref{eq:freq}, and the lower bound gives
\begin{equation}
C^{\mathrm{LP}}\leq C_s^*\leq\bar C_s(\pi')=\bar C_s(\tilde\pi)=C^{\mathrm{LP}}.
\end{equation}
Since $s$ is arbitrary, $C_s^*=C^{\mathrm{LP}}=C^*$ for every $s$, and $\tilde\pi$ attains $C^*$ and satisfies~\eqref{eq:freq} from every initial state. The decomposition of $\bm{x}^*$ then gives~\eqref{eq:mixture} with at most $r{+}1\leq K{+}1$ positive weights.
\end{IEEEproof}

\begin{IEEEproof}[Proof of Proposition~\ref{prop:effective-price}]
1) By~\eqref{eq:f0-sum}, $\lambda_0f_0(a)=\sum_k\lambda_0f_k(a)$, so~\eqref{eq:lagcost} becomes~\eqref{eq:effective-price}. A shift along $\bm{d}$ keeps every $\mu_k$, since $(\lambda_0+t)+(\lambda_k-t)=\mu_k$, so $\ell^{\boldsymbol{\lambda}+t\bm{d}}=\ell^{\boldsymbol{\lambda}}$ on $\mathcal{S}\times\mathcal{A}$. Hence $\bar L_s^{\boldsymbol{\lambda}+t\bm{d}}(\pi)=\bar L_s^{\boldsymbol{\lambda}}(\pi)$ for every $\pi\in\mathcal{P}$, and $L^*(\boldsymbol{\lambda}+t\bm{d})=L^*(\boldsymbol{\lambda})$.

2) By~\eqref{eq:dual-objective} and part~1), only the budget term of $D$ changes along $\bm{d}$, so
\begin{equation}
D(\boldsymbol{\lambda}+t\bm{d})-D(\boldsymbol{\lambda})=-tF_{\max}+t\sum_kF_{\max,k}=t\kappa.
\end{equation}

3) A dual maximizer exists by Lemma~\ref{lem:lambda-bound}. Let $\boldsymbol{\lambda}^*$ be any one. Set $\tau=\min_k\lambda_k^*\geq0$ if $\kappa>0$ and $\tau=-\lambda_0^*\leq0$ if $\kappa<0$. Then $\boldsymbol{\lambda}^*+\tau\bm{d}\geq0$, and the optimality of $\boldsymbol{\lambda}^*$ and~\eqref{eq:dual-shift} give
\begin{equation}
D(\boldsymbol{\lambda}^*)\geq D(\boldsymbol{\lambda}^*+\tau\bm{d})=D(\boldsymbol{\lambda}^*)+\tau\kappa.
\end{equation}
Hence $\tau\kappa\leq0$, while $\tau\kappa\geq0$ by construction, so $\tau=0$. If $\kappa=0$,~\eqref{eq:dual-shift} makes $D$ constant on the feasible segment $\{\boldsymbol{\lambda}+t\bm{d}:-\lambda_0\leq t\leq\min_k\lambda_k\}$, so $\boldsymbol{\lambda}^*-\lambda_0^*\bm{d}$ is a maximizer with zero first coordinate.
\end{IEEEproof}

\begin{IEEEproof}[Proof of Lemma~\ref{lem:lambda-bound}]
Let $F_{\max,0}=F_{\max}$. The chain induced by $\pi^{\mathrm{SA}}$ is irreducible by Lemma~\ref{lem:slater-comm}, so its averages do not depend on the initial state. By strict feasibility,
\begin{equation}
\bar F_j(\pi^{\mathrm{SA}})\leq F_{\max,j}-\sigma,\qquad j=0,\ldots,K.
\end{equation}
For any $\boldsymbol{\lambda}\geq0$, evaluating the inner infimum at $\pi^{\mathrm{SA}}$ gives
\begin{equation}
L^*(\boldsymbol{\lambda})
\leq \bar C(\pi^{\mathrm{SA}})+
\sum_{j=0}^{K}\lambda_j(F_{\max,j}-\sigma).
\end{equation}
Thus, by~\eqref{eq:dual-objective},
\begin{equation}
D(\boldsymbol{\lambda})
=L^*(\boldsymbol{\lambda})-\sum_{j=0}^{K}\lambda_jF_{\max,j}
\leq \bar C(\pi^{\mathrm{SA}})-\sigma\sum_{j=0}^{K}\lambda_j.
\end{equation}
The preceding inequality and $D(\bm{0})\geq0$ also show that the maximum is attained on $\{\boldsymbol{\lambda}\geq0:\|\boldsymbol{\lambda}\|_1\leq\Lambda_{\max}\}$, since values outside this set are negative. It remains to show that $D(\boldsymbol{\lambda}^*)=C^*$. Dualizing the budgets of~\eqref{eq:occupation-lp} gives the LP dual function $g(\boldsymbol{\lambda})=\min_{\bm{x}\in\mathcal{O}}\langle\ell^{\boldsymbol{\lambda}},\bm{x}\rangle-\sum_j\lambda_jF_{\max,j}$. The minimum over the polytope $\mathcal{O}$ is attained at a vertex, which is the stationary state--action law of some $\pi\in\mathcal{P}_{\mathrm{MD}}$ on a recurrent class $\mathcal{R}$ (proof of Theorem~\ref{thm:mixture}), so by~\eqref{eq:lag-affine} it equals $\bar L_{s'}^{\boldsymbol{\lambda}}(\pi)\geq L^*(\boldsymbol{\lambda})$ for $s'\in\mathcal{R}$. Conversely, a Bellman-optimal $\pi^*$ attains $L^*(\boldsymbol{\lambda})$ from every state (proof of Theorem~\ref{thm:pwlc-vector}), and its stationary law on one of its recurrent classes lies in $\mathcal{O}$. Hence $g=D$ on $\mathbb{R}_+^{K+1}$. As~\eqref{eq:occupation-lp} is feasible with a finite value, LP duality gives $\max_{\boldsymbol{\lambda}\geq0}g(\boldsymbol{\lambda})=C^{\mathrm{LP}}$, and $C^{\mathrm{LP}}=C^*$ by Theorem~\ref{thm:mixture}. Every dual maximizer therefore satisfies $D(\boldsymbol{\lambda}^*)=C^*$. Substituting $\boldsymbol{\lambda}=\boldsymbol{\lambda}^*$ into the last display yields
\begin{equation}
C^*\leq \bar C(\pi^{\mathrm{SA}})-\sigma\|\boldsymbol{\lambda}^*\|_1,
\end{equation}
which proves the first inequality in~\eqref{eq:lambda-bound}. The second follows from the nonnegativity of $C^*$.
\end{IEEEproof}

\begin{IEEEproof}[Proof of Proposition~\ref{prop:dsg}]
This is the guarantee of projected subgradient ascent with a constant step~\cite[Sec.~3.2]{Nesterov2018Lectures}, since $\|\bm{g}^n\|_2\leq\sqrt{K+1}$ and a maximizer $\boldsymbol{\lambda}^*\in\mathcal{L}$, which exists by Lemma~\ref{lem:lambda-bound}, satisfies $\|\boldsymbol{\lambda}^0-\boldsymbol{\lambda}^*\|_2\leq\Lambda_{\max}$.
\end{IEEEproof}

\begin{IEEEproof}[Proof of Proposition~\ref{prop:vis}]
1) We first verify the coordinate update. Fix $j$ and $\boldsymbol{\lambda}_{-j}$, and let $\boldsymbol{\lambda}(u)$ be $\boldsymbol{\lambda}$ with $\lambda_j=u$. For a pair $(\pi,\mathcal{R})$ and $s\in\mathcal{R}$, the averages of $\pi$ from $s$ are its class averages, so~\eqref{eq:dual-objective} and~\eqref{eq:pwlc-envelope} give $\varphi(u)\leq\psi_{\pi,\mathcal{R}}(u)$. A solve at $t$ returns a Bellman-optimal $\pi$ with a recurrent class $\mathcal{R}$, and $\pi$ attains $L^*(\boldsymbol{\lambda}(t))$ from every state (proof of Theorem~\ref{thm:pwlc-vector}), so equality holds at $u=t$. Hence $\varphi$ is the minimum of the finitely many lines~\eqref{eq:coordinate-line}, and the line $\psi_t$ returned at $t$ satisfies $\varphi\leq\psi_t$ with equality at $t$. As $\psi_t-\varphi$ is convex and nonnegative, $\psi_t$ touches $\varphi$ on an interval.

Let returned lines $\psi_-$ and $\psi_+$ have slopes $\psi_-'>0\geq\psi_+'$ and touch $\varphi$ at $t_-\leq t_+$. Their intersection $\hat t$ lies in $[t_-,t_+]$, since $\psi_--\psi_+$ is increasing, nonpositive at $t_-$, and nonnegative at $t_+$. If $\varphi(\hat t)=\psi_\pm(\hat t)$, then $\varphi\leq\psi_-$ gives $\varphi(u)<\varphi(\hat t)$ for $u<\hat t$, and $\varphi\leq\psi_+$ gives $\varphi(u)\leq\varphi(\hat t)$ for $u>\hat t$, so $\hat t$ is the smallest maximizer. The search starts from the solves at $0$ and $r_j$ and returns $0$ if $\psi_0'\leq0$ and $r_j$ if $\psi_{r_j}'>0$, which the same argument certifies. Otherwise, a solve at $\hat t$ that does not certify it has $\hat t\in(t_-,t_+)$ and returns a line with $\psi_{\hat t}(\hat t)=\varphi(\hat t)<\psi_\pm(\hat t)$, which replaces $\psi_-$ if $\psi_{\hat t}'>0$ and $\psi_+$ otherwise. The replaced line touches $\varphi$ on an interval that contains its own touch point but not $\hat t$, so every replaced line touches $\varphi$ only outside the current bracket $(t_-,t_+)$, whereas $\psi_{\hat t}$ touches it at $\hat t$ inside. Each solve that does not certify therefore returns a line not returned before, and a coordinate update uses at most $\bar P_j+2$ solves.

If an update starts from an iterate in $\mathcal{L}$, then $\lambda_j\in[0,r_j]$, so the updated iterate stays in $\mathcal{L}$ and $D$ does not decrease. By induction from $\bm{\lambda}=\bm{0}$, all iterates lie in $\mathcal{L}$ and $D$ is nondecreasing along them. Each cycle that fails the stopping test raises $D$ by at least $\xi$, and $D\leq C^*$ by weak duality and Theorem~\ref{thm:mixture}, so at most $\lceil(C^*-D(\bm{0}))/\xi\rceil+1$ cycles run.

2) If the final cycle moves no coordinate, then, for every $j$, $\lambda_j^\dagger$ maximizes the restriction $\varphi_j$ of $D$ to coordinate $j$ through $\boldsymbol{\lambda}^\dagger$ on $[0,r_j^\dagger]$, where $r_j^\dagger$ is $r_j$ at $\boldsymbol{\lambda}^\dagger$. For $u>r_j^\dagger$, the bound $D(\boldsymbol{\lambda})\leq\bar C(\pi^{\mathrm{SA}})-\sigma\sum_i\lambda_i$ from the proof of Lemma~\ref{lem:lambda-bound} and $\Lambda_{\max}=\bar C(\pi^{\mathrm{SA}})/\sigma$ give
\begin{equation}
\varphi_j(u)\leq\sigma(r_j^\dagger-u)<0\leq D(\bm{0})\leq D(\boldsymbol{\lambda}^\dagger),
\end{equation}
where $D(\bm{0})=\inf_{\pi}\bar C_s(\pi)\geq0$ and the last inequality is part~1). Hence $\boldsymbol{\lambda}^\dagger$ maximizes $D$ along every coordinate in $\mathbb{R}_+^{K+1}$.

3) Fix $s$, extend $L^*$ and $D$ to $\mathbb{R}^{K+1}$ as in Theorem~\ref{thm:pwlc-vector}, let $\bar F_j^\dagger$ be the common frequencies of the inner-optimal pairs at $\boldsymbol{\lambda}^\dagger$, and let $\bm{g}^\dagger=(\bar F_j^\dagger-F_{\max,j})_j$. Let $\pi$ be active at $\boldsymbol{\lambda}^\dagger$. Its averages from $s$ are convex combinations, with absorption probabilities $w_i$, of its class averages over its recurrent classes $\mathcal{R}_i$~\cite[App.~A]{Puterman1994}. Each class gain $\bar C(\pi;\mathcal{R}_i)+\sum_j\lambda_j^\dagger\bar F_j(\pi;\mathcal{R}_i)$ is the Lagrangian average of $\pi$ from a state of $\mathcal{R}_i$ and is thus at least $L^*(\boldsymbol{\lambda}^\dagger)$, while their $w$-weighted average equals $L^*(\boldsymbol{\lambda}^\dagger)$ because $\pi$ is active. Every class with $w_i>0$ is therefore inner-optimal, and $\bar F_{j,s}(\pi)=\bar F_j^\dagger$. By~\eqref{eq:superdiff} and~\eqref{eq:dual-objective}, $\partial D(\boldsymbol{\lambda}^\dagger)=\{\bm{g}^\dagger\}$, so $D$ is differentiable at $\boldsymbol{\lambda}^\dagger$ with gradient $\bm{g}^\dagger$~\cite[Thm.~25.1]{Rockafellar1970Convex}. Part~2) along $\pm\bm{e}_j$ within $\mathbb{R}_+^{K+1}$ then gives $g_j^\dagger\leq0$ and $\lambda_j^\dagger g_j^\dagger=0$ for every $j$, and concavity gives, for every $\boldsymbol{\lambda}\geq0$,
\begin{equation}
D(\boldsymbol{\lambda})\leq D(\boldsymbol{\lambda}^\dagger)+\langle\bm{g}^\dagger,\boldsymbol{\lambda}-\boldsymbol{\lambda}^\dagger\rangle=D(\boldsymbol{\lambda}^\dagger)+\langle\bm{g}^\dagger,\boldsymbol{\lambda}\rangle\leq D(\boldsymbol{\lambda}^\dagger).
\end{equation}
Thus $\boldsymbol{\lambda}^\dagger$ maximizes $D$, and $D(\boldsymbol{\lambda}^\dagger)=C^*$ by strong duality (proof of Lemma~\ref{lem:lambda-bound}).
\end{IEEEproof}

\section{Proofs for Section~\ref{sec:decomp}}\label{app:decomp}

\begin{IEEEproof}[Proof of Theorem~\ref{thm:decomp}]
Fix $\boldsymbol{\lambda}\geq0$, which we omit from relaxed and source quantities, and let $\mu_k=\lambda_0+\lambda_k$, $\mathcal{A}_m=\mathcal{K}_m\cup\{0\}$, $\mathbb{E}_s^{\pi}[\cdot]=\mathbb{E}^{\pi}[\cdot\mid S_1=s]$, and $P_m$ be the matrix with rows $(s^m,a^m)$ given by~\eqref{eq:local-kernel} with $a=(a^m,m)$, read as $(0,0)$ if $a^m=0$. Relaxed actions are $\bm{a}=(a^m)_m\in\mathcal{A}_{\mathrm{rel}}=\prod_m\mathcal{A}_m$, which defines a weakly coupled relaxation~\cite{Whittle1988RestlessBandits,Hawkins2003Thesis,Adelman2008Weakly} that permits several transmissions by the same sensor in a slot. Each activated edge $(a^m,m)$ has its own Bernoulli$(p_s^{a^m})$ outcome, independent of all else. A relaxed policy $\pi'$ draws $\bm{a}_t\sim\pi'_t(\cdot\mid\mathsf{I}_t)$, where $\mathsf{I}_t$ is defined as in Section~\ref{sec:formulation} and records all edge outcomes. Thus $P_{\mathrm{rel}}(s'\mid s,\bm{a})=\prod_mP_m(s'^m\mid s^m,a^m)$. Let $\ell_{\mathrm{rel}}$ and $\bar L_{\mathrm{rel},s}$ be defined as~\eqref{eq:lagcost} and $\bar L_s^{\boldsymbol{\lambda}}$, with the counts $\sum_{(k,m)\in\mathcal{E}}g_{k,m}$ and $\sum_{m\in\mathcal{M}_k}g_{k,m}$ in place of $f_0$ and $f_k$ and with $\tilde X_t^m(a^m,H_t)$ of~\eqref{eq:sourcecost} in~\eqref{eq:cae}. By linearity and regrouping by source,
\begin{align}
\ell_{\mathrm{rel}}(s,\bm{a})
&=\sum_m\Bigl[c_m(s^m,a^m)+\sum_{k\in\mathcal{K}_m}\mu_kg_{k,m}(a^m)\Bigr] \notag\\
&=\sum_m\ell_m(s^m,a^m).\label{eq:rel-stage}
\end{align}

We first prove~\eqref{eq:decomp-cost}. For $\pi=\prod_m\pi^m$, the product forms of $\pi$ and $P_{\mathrm{rel}}$ give $P_\pi=\bigotimes_mP_{\pi^m}$, so $(S_t^m,a_t^m)$ has the same law under $\mathbb{E}_s^{\pi}$ and $\mathbb{E}_{s^m}^{\pi^m}$. The Ces\`aro limit of $P_{\pi^m}^{t}$ exists~\cite[App.~A]{Puterman1994}, so each average of~\eqref{eq:rel-stage} converges, and summing over sources gives~\eqref{eq:decomp-cost}. We call its $m$th summand $\bar L_m(\pi^m)$.

Next, we show that the relaxed optimum is the sum of the source optima. The source MDP $(\mathcal{S}^m,\mathcal{A}_m,P_m,\ell_m)$ is finite and communicating (by the proof of Lemma~\ref{lem:slater-comm}), so~\cite[Sec.~8.3, Ch.~9]{Puterman1994} gives its state-independent optimal gain $L_m^*$ and a bias vector $h_m$ with
\begin{equation}
L_m^*+h_m(s^m)=\min_{a^m}F_m(s^m,a^m),\quad F_m=\ell_m+P_mh_m,
\end{equation}
attained by any minimizing selector $\pi_*^m$. With $\bar C_m$ defined by a $\limsup$ as for $\bar C_s$, subadditivity of $\limsup$, $\mu_k\geq0$, and the optimality of $L_m^*$ give, for every source policy $\pi^m$,
\begin{equation}
\bar L_m(\pi^m)\geq\limsup_{T}\frac1T\sum_{t=1}^T\mathbb{E}_{s^m}^{\pi^m}[\ell_m(S_t^m,a_t^m)]\geq L_m^*.
\end{equation}
Both inequalities hold with equality for $\pi_*^m$ by the first part, so $L_m^*$ is the value of~\eqref{eq:subcmdp}. Let $h_\Sigma(s)=\sum_mh_m(s^m)$ and $L_\Sigma^*=\sum_mL_m^*$. By~\eqref{eq:rel-stage} and the product forms of $P_{\mathrm{rel}}$ and $\mathcal{A}_{\mathrm{rel}}$, the minimization separates by source,
\begin{align}
\min_{\bm{a}}(\ell_{\mathrm{rel}}+P_{\mathrm{rel}}h_\Sigma)(s,\bm{a})
&=\sum_m\min_{a^m}F_m(s^m,a^m) \notag\\
&=L_\Sigma^*+h_\Sigma(s),\label{eq:rel-bellman}
\end{align}
with minimizer $(\pi_*^m(s^m))_m$. Telescoping~\eqref{eq:rel-bellman} along $(S_t,\bm{a}_t)$, with $\mathbb{E}_s^{\pi'}[h_\Sigma(S_{t+1})\mid\mathsf{I}_t,\bm{a}_t]=(P_{\mathrm{rel}}h_\Sigma)(S_t,\bm{a}_t)$, gives for every relaxed policy $\pi'$
\begin{equation}
\sum_{t=1}^T\mathbb{E}_s^{\pi'}[\ell_{\mathrm{rel}}(S_t,\bm{a}_t)]-TL_\Sigma^*\geq-2\|h_\Sigma\|_\infty,
\end{equation}
and the two sides differ by at most $2\|h_\Sigma\|_\infty$ under $\pi_*=\prod_m\pi_*^m$, which attains~\eqref{eq:rel-bellman}. Hence $\inf_{\pi'}\bar L_{\mathrm{rel},s}(\pi')=\bar L_{\mathrm{rel}}(\pi_*)=L_\Sigma^*$, which is the second claim. By the first part and the inequalities above, a product policy attains this value if and only if every $\pi^m$ attains~\eqref{eq:subcmdp}.

Finally, we prove the first inequality in~\eqref{eq:relaxed-bound}, that is, $L^*(\boldsymbol{\lambda})\geq L_\Sigma^*$. Let $\iota:\mathcal{A}\to\mathcal{A}_{\mathrm{rel}}$ map $(0,0)$ to $\bm{0}$ and $(k,m)$ to $a^m=k$, $a^n=0$ ($n\neq m$). For $\pi\in\mathcal{P}$, the relaxed policy $\iota\circ\pi$ plays $\iota(A_t)$ with $A_t\sim\pi_t(\cdot\mid\mathsf{I}_t)$, and $H_t$ is the outcome of the active edge. Given $\mathsf{I}_t$ and $A_t=(k,m)$, both models draw $H_t\sim\,$Bernoulli$(p_s^k)$ independently of $\mathsf{I}_t$ and build $S_{t+1}$ by $(\bm{Q}^n)_n$ and~\eqref{eq:recon-next}, so $(S_t,A_t,H_t)_t$ has the same law under $\pi$ and $\iota\circ\pi$. In addition, $\ell_{\mathrm{rel}}(s,\iota(a))=\ell^{\boldsymbol{\lambda}}(s,a)$ by~\eqref{eq:actuation-estimate},~\eqref{eq:cae},~\eqref{eq:effective-price}, and~\eqref{eq:rel-stage}. Hence
\begin{align}
L^*(\boldsymbol{\lambda})
&=\inf_{\pi\in\mathcal{P}}\bar L_s^{\boldsymbol{\lambda}}(\pi)
=\inf_{\pi\in\mathcal{P}}\bar L_{\mathrm{rel},s}(\iota\circ\pi) \notag\\
&\geq\inf_{\pi'}\bar L_{\mathrm{rel},s}(\pi')=L_\Sigma^*.
\end{align}
\end{IEEEproof}

\begin{IEEEproof}[Proof of Proposition~\ref{prop:delay-rel}]
Fix $p\in(0,1]$ and let $H_t$, $t\geq1$, be the i.i.d.\ Bernoulli$(p)$ success indicators in~\eqref{eq:steady-mismatch}, independent of $(\hat X_1^m,X_1^m,X_2^m,\ldots)$, so that $\hat X_{t+1}^m=X_t^m$ if $H_t=1$ and $\hat X_{t+1}^m=\hat X_t^m$ otherwise. Under $\pi_i^\infty$, $i\in\{1,2\}$, $A_t=(k_i,m)$ for all $t$, and~\eqref{eq:recon-next} is this recursion with $p=p_i$ and $H_t=H_t^{k_i}$, which are i.i.d.\ and independent of the sources by Section~\ref{sec:system}, while the delay $d_{k_i}$ does not enter it.

We first compute the limit in~\eqref{eq:steady-mismatch}. Let $\ell_t=t-\max\{\tau<t:H_\tau=1\}$, with $\ell_t=t$ if $H_1=\cdots=H_{t-1}=0$. Then $\hat X_t^m=X_{t-\ell_t}^m$ if $\ell_t<t$, $\hat X_t^m=\hat X_1^m$ if $\ell_t=t$, and $\ell_t$, a function of $(H_1,\ldots,H_{t-1})$, is independent of $(\hat X_1^m,X_1^m,\ldots,X_t^m)$ with $\mathbb{P}(\ell_t=\ell)=p(1-p)^{\ell-1}$ for $\ell<t$ and $\mathbb{P}(\ell_t=t)=(1-p)^{t-1}$. Conditioning on $\ell_t$ and using $\mathbb{P}(X_{t-\ell}^m=j,X_t^m=x)=\mathbb{P}(X_{t-\ell}^m=j)[(\bm{Q}^m)^{\ell}]_{jx}$ gives
\begin{align}
&\mathbb{E}\bigl[\delta^m(X_t^m,\hat X_t^m)\bigr] \notag\\
&=\sum_{\ell=1}^{t-1}p(1-p)^{\ell-1}
\sum_{j,x\in\mathcal{X}^m}\mathbb{P}(X_{t-\ell}^m=j)\,
[(\bm{Q}^m)^{\ell}]_{jx} \notag\\
&\qquad\times\delta^m(x,j)
+(1-p)^{t-1}\,\mathbb{E}\bigl[\delta^m(X_t^m,\hat X_1^m)\bigr].\label{eq:mismatch-t}
\end{align}
Now let $t\to\infty$. For each fixed $\ell$, $\mathbb{P}(X_{t-\ell}^m=j)\to\pi_j^m$, as $\bm{Q}^m$ is finite, irreducible, and aperiodic~\cite[App.~A]{Puterman1994}. With $\delta^m_{\max}=\max_{x,j}\delta^m(x,j)$, the $\ell$th summand in~\eqref{eq:mismatch-t}, set to $0$ for $\ell\geq t$, is at most $p(1-p)^{\ell-1}\delta^m_{\max}$, which is summable, so dominated convergence applies, and the last term is at most $(1-p)^{t-1}\delta^m_{\max}\to0$. Exchanging the finite sums with the absolutely convergent series and using~\eqref{eq:refresh-resolvent} with the Neumann series $\sum_{\ell\geq1}p(1-p)^{\ell-1}(\bm{Q}^m)^{\ell}=p\bm{Q}^m[\bm{I}-(1-p)\bm{Q}^m]^{-1}$, valid as $\|(1-p)\bm{Q}^m\|_\infty=1-p<1$, we obtain
\begin{align}
\bar\delta^m(p)
&=\sum_{\ell=1}^{\infty}p(1-p)^{\ell-1}
\sum_{j,x\in\mathcal{X}^m}\pi_j^m[(\bm{Q}^m)^{\ell}]_{jx}\,\delta^m(x,j) \notag\\
&=\sum_{j\in\mathcal{X}^m}\pi_j^m\sum_{x\in\mathcal{X}^m}
[\bm{R}_m(p)]_{jx}\,\delta^m(x,j).
\end{align}
Thus the limit in~\eqref{eq:steady-mismatch} exists for every initial state and equals~\eqref{eq:steady-mismatch-explicit}, and under $\pi_i^\infty$, $\mathbb{E}[\delta^m(X_t^m,\hat X_t^m)]\to\bar\delta^m(p_i)$.

It remains to compute the average CAE. For $s^m=(x,\hat x)$ and $k\in\{k_1,k_2\}$, \eqref{eq:sourcecost} and~\eqref{eq:actuation-estimate} with $A_t=(k,m)$ give
\begin{equation}
c_m(s^m,k)=\omega_m\bigl(1-p_s^k\,\mathbb{I}\{d_k=0\}\bigr)\,\delta^m(x,\hat x),
\end{equation}
since $\tilde X_t^m=x$ on $\{d_k=0,H_t^k=1\}$, whose conditional probability is $p_s^k\mathbb{I}\{d_k=0\}$ because $H_t^k$ is independent of $S_t^m$, $\tilde X_t^m=\hat x$ otherwise, and $\delta^m(x,x)=0$. Take $a_t^m=k_i$ in the definition of $\bar C_m$ before Theorem~\ref{thm:decomp}. As $p_s^{k_i}=p_i$ and Ces\`aro means preserve the limit just obtained,
\begin{align}
\bar C_m(\pi_i^\infty)
&=\limsup_{T\to\infty}\frac{1}{T}\sum_{t=1}^{T}
\mathbb{E}\bigl[c_m(S_t^m,k_i)\bigr] \notag\\
&=\omega_m\bigl(1-p_i\,\mathbb{I}\{d_{k_i}=0\}\bigr)\,
\bar\delta^m(p_i).
\end{align}
As $d_{k_1}=0$ and $d_{k_2}=1$, the factor is $1-p_1$ for $i=1$ and $1$ for $i=2$, which proves~\eqref{eq:Ck1} and~\eqref{eq:Ck2}.
\end{IEEEproof}

\begin{IEEEproof}[Proof of Proposition~\ref{prop:source-gains}]
Fix a source and a price vector. The source MDP is finite and communicating: the reachability construction of Lemma~\ref{lem:slater-comm} applies to a single source using any covering sensor. Since the Lagrangian costs are also bounded, the average-cost Bellman result used in Theorem~\ref{thm:bellman} gives a constant optimal gain $L_m^*(\boldsymbol{\lambda})$ and a finite bias vector $\bm{h}_m^{\boldsymbol{\lambda}}$.

Write $P_m(\cdot\mid s^m,a^m)$ for the source kernel and define the Bellman action value
\begin{equation}
F_m(s^m,a^m)=\ell_m^{\boldsymbol{\lambda}}(s^m,a^m)
+\sum_{s'}P_m(s'\mid s^m,a^m)h_m^{\boldsymbol{\lambda}}(s').
\end{equation}
Its minimum over $a^m\in\mathcal{K}_m\cup\{0\}$ equals $L_m^*(\boldsymbol{\lambda})+h_m^{\boldsymbol{\lambda}}(s^m)$. At $s^m=(x,\hat x)$, idling incurs $\omega_m\delta^m(x,\hat x)$. Activating sensor $k$ reduces the current cost by $p_s^k(1-d_k)\omega_m\delta^m(x,\hat x)$ and adds the price $\mu_k$. By~\eqref{eq:local-kernel}, failure leaves the stored estimate at $\hat x$, while success replaces it by $x$ under either delay. The difference between the idle and active continuation values is consequently
\begin{equation}
p_s^k\sum_y Q^m_{xy}
\bigl[h_m^{\boldsymbol{\lambda}}(y,\hat x)-h_m^{\boldsymbol{\lambda}}(y,x)\bigr]
=p_s^k b_m^{\boldsymbol{\lambda}}(x,\hat x).
\end{equation}
Combining the cost and continuation differences gives $F_m(s^m,0)-F_m(s^m,k)=\Gamma_{k,m}^{\boldsymbol{\lambda},\mathrm{loc}}(s^m)$, proving~\eqref{eq:source-activation-gain} and the optimality of the gain-maximizing policy.
\end{IEEEproof}

\begin{IEEEproof}[Proof of Corollary~\ref{cor:nonoverlap}]
Identify $k(m)$ with $1$, so $a^m\in\{0,1\}$. Let $\ell_m=c_m+\lambda_{k(m)}a^m$, so $\ell_m^{\bm\lambda}=\ell_m+\lambda_0a^m$. Then
\begin{equation}
J_M^{\mathrm{rel}}\stackrel{(a)}{\leq}J_M^{\mathrm{hard}}\stackrel{(b)}{\leq}J_M^{\mathrm{ind}},
\end{equation}
where (a) holds as per-slot budgets imply time-average ones, and (b) as the index policy activates at most $B_M$ sources. With $\mathcal{O}_m$ the polytope~\eqref{eq:occupation-polytope} of $P_m$ and $x(\mathcal{S}^m,1)=\sum_sx(s,1)$,
\begin{align}
J_M^{\mathrm{rel}}
&\stackrel{(c)}{=}\min\Bigl\{\sum_m\langle\bm\ell_m,\bm x^m\rangle:
\bm x^m\in\mathcal{O}_m, \notag\\
&\qquad\qquad\ \sum_mx^m(\mathcal{S}^m,1)\leq B_M\Bigr\} \notag\\
&\stackrel{(d)}{=}\max_{\lambda_0\geq0}\Bigl\{\sum_m
\min_{\bm x\in\mathcal{O}_m}\langle\bm\ell_m^{\bm\lambda},\bm x\rangle
-\lambda_0B_M\Bigr\} \notag\\
&\stackrel{(e)}{=}\max_{\lambda_0\geq0}\Bigl\{\sum_mL_m^*(\bm\lambda)-\lambda_0B_M\Bigr\}.
\end{align}
Here, (c) applies the proof of Theorem~\ref{thm:mixture} to the relaxed model, which is communicating by Lemma~\ref{lem:slater-comm}, and its invariant occupation vectors marginalize onto $\prod_m\mathcal{O}_m$, since summing the balance equations gives marginals in each $\mathcal{O}_m$ and $\prod_m\bm x^m$ is invariant for the kernel $\prod_mP_m$. Equality (d) is LP strong duality, which holds because idling is feasible, and the Lagrangian separates across sources as in Theorem~\ref{thm:decomp}. Equality (e) applies the proof of Theorem~\ref{thm:mixture} to each source MDP. At a maximizing $\lambda_0$ and $\nu=\lambda_0+\lambda_{k(m)}$, the subsidy problem of Definition~\ref{def:whittle} has cost $\ell_m^{\bm\lambda}-\nu$, so by~\eqref{eq:whittle-def} the policy that activates when $\widehat W_{k(m),m}\geq0$ selects an optimal action in every state with $\widehat W_{k(m),m}\neq0$.

Let class $\iota$ have sources $\mathcal{M}^\iota$, common $(\mathcal{O}_\iota,\bm\ell_\iota,L_\iota^*)$, and $|\mathcal{M}^\iota|/M\to\chi_\iota$. Let $\bm y^*$ minimize $\langle\bm\ell,\bm y\rangle=\sum_\iota\langle\bm\ell_\iota,\bm y^\iota\rangle$ over
\begin{equation}
\mathcal{Y}_\infty=\Bigl\{\bm y:\bm y^\iota\in\chi_\iota\mathcal{O}_\iota,\ \sum_\iota y^\iota(\mathcal{S}^\iota,1)\leq b\Bigr\}.
\end{equation}
Let $\varpi_M$ be the Ces\`aro-limit law under the index policy~\cite[App.~A]{Puterman1994} and $y_M^\iota(s,a)=M^{-1}\sum_{m\in\mathcal{M}^\iota}\mathbb{I}\{S^m=s,a^m=a\}$. By hypothesis, $\|\bm y_M-\bm y^*\|_1\to0$ in $\varpi_M$-probability, so
\begin{align}
\frac{J_M^{\mathrm{ind}}}{M}
&\stackrel{(f)}{=}\mathbb{E}_{\varpi_M}\langle\bm\ell,\bm y_M\rangle
\stackrel{(g)}{\leq}\langle\bm\ell,\bm y^*\rangle+o(1) \notag\\
&\stackrel{(h)}{=}\sum_\iota\chi_\iota L_\iota^*(\bm\lambda^\infty)-\lambda_0^\infty b+o(1) \notag\\
&\stackrel{(i)}{\leq}J_M^{\mathrm{rel}}/M+o(1)\stackrel{(a)}{\leq}J_M^{\mathrm{hard}}/M+o(1).
\end{align}
Here, (f) follows from $J_M^{\mathrm{ind}}=\mathbb{E}_{\varpi_M}\sum_m\ell_m(S^m,a^m)$, and (g) from H\"older's inequality, $\|\bm y_M-\bm y^*\|_1\leq2$, and bounded convergence. Equality (h) follows from (d)--(e) for $\mathcal{Y}_\infty$, with $\min_{\chi\mathcal{O}_\iota}\langle\bm\ell_\iota^{\bm\lambda},\bm y\rangle=\chi L_\iota^*(\bm\lambda)$ and a maximizer $\lambda_0^\infty$ in $\bm\lambda^\infty$. Inequality (i) follows from~(e) at $\lambda_0^\infty$, $|\mathcal{M}^\iota|/M\to\chi_\iota$, and $B_M/M\to b$. With~(b), this proves~\eqref{eq:index-asymptotic}.
\end{IEEEproof}

\section{Proofs for Section~\ref{sec:dpp}}\label{app:dpp}

\begin{IEEEproof}[Proof of Theorem~\ref{thm:dpp}]
Let $F_{\max,0}=F_{\max}$ and define the quadratic Lyapunov function $\Gamma(\bm{z})=\frac{1}{2}\sum_{j=0}^{K}Z_j^2$. From
\begin{equation}
\bigl(\max\{Z-b,0\}+a\bigr)^2
\leq Z^2+a^2+b^2+2Z(a-b),
\end{equation}
with $a=f_j(A_t)\in\{0,1\}$ and $b=F_{\max,j}\in(0,1]$, we obtain the conditional drift bound
\begin{equation}\label{eq:drift-bound}
\Delta(\bm{z}_t) \leq B + \mathbb{E}\Bigl\{\sum_{j=0}^{K}Z_j(t)\bigl(f_j(A_t)-F_{\max,j}\bigr)\,\Big|\, \bm{z}_t\Bigr\},
\end{equation}
where $B=\frac{1}{2}\bigl[(1+F_{\max}^2)+\sum_k(1+F_{\max,k}^2)\bigr]$. Consider the state-independent policy $\pi^{\mathrm{SA}}$ of Lemma~\ref{lem:slater-comm}, whose per-slot activation probabilities satisfy $\mathbb{E}[f_j(A^{\mathrm{SA}}_t)\mid\bm{z}_t,S_t]\leq F_{\max,j}-\sigma$ in every slot. Since~\eqref{eq:dpprule} minimizes $V\tilde c_t(a)+\sum_j Z_j(t)f_j(a)$ and $0\leq\tilde c_t(a)\leq 2c_{\max}$, comparison with $\pi^{\mathrm{SA}}$ gives
\begin{align}
&V\mathbb{E}[\tilde c_t(A^*_t)\mid\bm{z}_t]+\mathbb{E}\Bigl[\sum_j Z_j(t)f_j(A^*_t)\,\Big|\,\bm{z}_t\Bigr]\notag\\
&\quad\leq 2Vc_{\max} + \sum_{j}Z_j(t)\bigl(F_{\max,j}-\sigma\bigr).\label{eq:dpp-comparator}
\end{align}
Substituting~\eqref{eq:dpp-comparator} into~\eqref{eq:drift-bound} and dropping the nonnegative penalty term yields
\begin{equation}
\Delta(\bm{z}_t)
\leq B+2Vc_{\max}
-\sigma\sum_{j=0}^{K}Z_j(t).
\end{equation}
Summing this drift inequality gives strong stability and the stated backlog bound. The queue increments are bounded, so strong stability also implies mean-rate stability~\cite[Ch.~4]{Neely2010Stochastic}. Finally, the queue recursion gives
\begin{equation}
\sum_{t=1}^{T} f_j(A_t)-TF_{\max,j}\leq Z_j(T+1),
\end{equation}
so mean-rate stability implies every constraint in~\eqref{eq:freq}.
\end{IEEEproof}

\begin{IEEEproof}[Proof of Proposition~\ref{prop:horizon}]
Let $\bm{u}=\omega_m\bigl(\delta^m(y,\hat x)-\delta^m(y,x)\bigr)_{y\in\mathcal{X}^m}$, so that $u_x=\omega_m\delta^m(x,\hat x)$. By~\eqref{eq:local-kernel} and~\eqref{eq:actuation-estimate}, only a success of $(k,m)$, with probability $p_s^k$, changes the CAE, and it sets $\tilde X_t^m=x$ if $d_k=0$ and $\hat X_{t+h}^m=x$ for $1\leq h\leq H$. Hence
\begin{equation}
U^{H}_{k,m}=p_s^k\Bigl((1-d_k)u_x+\sum_{h=1}^{H}\bigl[(\bm{Q}^m)^h\bm{u}\bigr]_x\Bigr).
\end{equation}
Let $\bm{\Pi}=N_m^{-1}\bm{1}\bm{1}^{\top}$. Since $\bm{Q}^m=\theta_m\bm{I}+(1-\theta_m)\bm{\Pi}$ and $\bm{\Pi}^2=\bm{\Pi}$, $(\bm{Q}^m)^h=\bm{\Pi}+\theta_m^h(\bm{I}-\bm{\Pi})$. As $\bm{Q}^m$ is symmetric, $\boldsymbol{\pi}^m$ is uniform, so~\eqref{eq:long-run-cost} gives $\bm{\Pi}\bm{u}=(g^m_{\hat x}-g^m_x)\bm{1}$. Substituting these into the sum yields
\begin{equation}
\frac{U^{H}_{k,m}}{p_s^k}=\Bigl(\sum_{h=d_k}^{H}\theta_m^h\Bigr)u_x+(H-\Theta_H)\bigl(g^m_{\hat x}-g^m_x\bigr),
\end{equation}
and the geometric sum $\sum_{h=d_k}^{H}\theta_m^h=(1-\theta_m^{H+1-d_k})\bigl[1-d_k+\theta_m/(1-\theta_m)\bigr]$ gives~\eqref{eq:horizon-credit}.
\end{IEEEproof}

\begin{IEEEproof}[Proof of Corollary~\ref{cor:idx-dpp}]
Let $\Psi^{\mathrm{I}}_t(a)=-VW_a(S_t)+\sum_jZ_j(t)f_j(a)$, and draw $A_t^{\mathrm{SA}}$ from $\pi^{\mathrm{SA}}$ independently of $(\bm{z}_t,S_t)$. Since $A_t^{\mathrm{I}}$ minimizes~\eqref{eq:idx-dpp}, $\Psi^{\mathrm{I}}_t(A_t^{\mathrm{I}})\leq\Psi^{\mathrm{I}}_t(A_t^{\mathrm{SA}})$, and since $W_{A_t^{\mathrm{I}}}(S_t)-W_{A_t^{\mathrm{SA}}}(S_t)\leq\bar W$ and $V\geq0$,
\begin{align}
\sum\nolimits_jZ_j(t)f_j(A_t^{\mathrm{I}})
&=\Psi^{\mathrm{I}}_t(A_t^{\mathrm{I}})+VW_{A_t^{\mathrm{I}}}(S_t) \notag\\
&\leq\Psi^{\mathrm{I}}_t(A_t^{\mathrm{SA}})+VW_{A_t^{\mathrm{I}}}(S_t) \notag\\
&\leq V\bar W+\sum\nolimits_jZ_j(t)f_j(A_t^{\mathrm{SA}}).
\end{align}
Taking $\mathbb{E}[\cdot\mid\bm{z}_t]$, using $\mathbb{E}[f_j(A_t^{\mathrm{SA}})\mid\bm{z}_t,S_t]=\bar F_j(\pi^{\mathrm{SA}})\leq F_{\max,j}-\sigma$ by~\eqref{eq:strict-feasibility}, and substituting the result into~\eqref{eq:drift-bound} in place of~\eqref{eq:dpp-comparator} gives
\begin{equation}
\Delta(\bm{z}_t)\leq B+V\bar W-\sigma\sum_{j=0}^{K}Z_j(t).
\end{equation}
The remaining steps of the proof of Theorem~\ref{thm:dpp} apply with $2c_{\max}$ replaced by $\bar W$.
\end{IEEEproof}

\begin{IEEEproof}[Proof of Theorem~\ref{thm:ucb-dpp}]
1) Feasibility requires only that the estimated costs be bounded. Since $\hat c_t^{\mathrm{UCB}}(a)$ evaluates~\eqref{eq:lookahead-cost} at a probability in $[0,1]$, $0\leq\hat c_t^{\mathrm{UCB}}(a)\leq2c_{\max}$. Let $\mathbb{E}_t[\cdot]=\mathbb{E}[\cdot\mid\bm{z}_t]$. Because $A_t^{\mathrm{UCB}}$ minimizes $\hat\Psi_t(a)=V\hat c_t^{\mathrm{UCB}}(a)+\sum_jZ_j(t)f_j(a)$, comparison with $\pi^{\mathrm{SA}}$ gives
\begin{equation}
\mathbb{E}_t\Bigl[\sum_jZ_j(t)f_j(A^{\mathrm{UCB}}_t)\Bigr]
\leq 2Vc_{\max}+\sum_jZ_j(t)(F_{\max,j}-\sigma).
\end{equation}
Substitution into~\eqref{eq:drift-bound} yields the drift inequality in the proof of Theorem~\ref{thm:dpp}, hence strong stability and the backlog bound. Bounded increments also yield mean-rate stability. Forced exploration affects at most $K$ slots, so its contribution to the time averages is $o(1)$. The path-wise queue inequality then gives all time-average constraints.

2) Fix a slot $t$ after exploration. Applying Hoeffding's inequality with a union bound over possible sample counts and sensors gives
\begin{equation}
\mathbb{P}\bigl(\exists k:\ |\hat p_s^k(t)-p_s^k|>u_k(t)\bigr)\leq 2Kt^{1-2\alpha}.
\end{equation}
On the complementary event, $p_s^k\leq\tilde p_s^k(t)\leq p_s^k+2u_k(t)$. For a fixed state and edge,~\eqref{eq:lookahead-cost} is affine in $p_s^k$ with slope bounded in magnitude by $2c_{\max}$, so
\begin{equation}
\bigl|\hat c_t^{\mathrm{UCB}}(a)-\tilde c_t(a)\bigr|\leq 4c_{\max}u_{k(a)}(t).
\end{equation}
Therefore, for any comparator $a$,
\begin{align}
\Psi_t(A_t^{\mathrm{UCB}})
&\leq \hat\Psi_t(A_t^{\mathrm{UCB}})+4Vc_{\max}u_{k(t)}(t) \notag\\
&\leq \hat\Psi_t(a)+4Vc_{\max}u_{k(t)}(t) \notag\\
&\leq \Psi_t(a)+4Vc_{\max}\bigl(u_{k(t)}(t)+u_{k(a)}(t)\bigr),
\end{align}
which proves~\eqref{eq:ucb-regret}. Finally, grouping the non-exploration slots by selected sensor and applying Cauchy--Schwarz gives
\begin{equation}
\sum_{t=1}^{T}u_{k(t)}(t)
\leq \sqrt{\alpha\log T}\sum_{k=1}^{K}\sum_{n=1}^{N_k(T+1)}\frac{1}{\sqrt n}
\leq 2\sqrt{\alpha K T\log T}.
\end{equation}
Adding the exploration slots and dividing by $T$ gives~\eqref{eq:ucb-avg}.
\end{IEEEproof}

\ifCLASSOPTIONcaptionsoff
  \newpage
\fi

\bibliographystyle{IEEEtran}
\bibliography{references}

\end{document}